\documentclass[twocolumn]{openjournal}
\usepackage{graphicx}
\usepackage{accsupp}
\usepackage{hyperref}
\usepackage{ragged2e}
\usepackage{booktabs}
\hypersetup{breaklinks,colorlinks,citecolor=blue,urlcolor=cyan}
\usepackage{bm}

\newcommand{\orcidauthor}[3]{\author{#2$^{#3}$ \href{http://orcid.org/#1}{\includegraphics[scale=0.04]{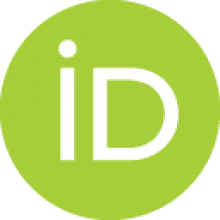}}}}

\begin{document}

\title{\vspace{-6mm}A Global Census of the M81 Group Stellar Halo out to the Virial Radius with \textit{Euclid} \vspace{-14mm}}

\orcidauthor{0000-0002-5564-9873}{Eric F.\ Bell}{1,\star}
\orcidauthor{0000-0003-2599-7524}{Adam Smercina}{2}
\orcidauthor{0009-0001-1147-6851}{Benjamin N.\ Velguth}{3,\dagger}
\orcidauthor{0000-0003-2325-9616}{Antonela Monachesi}{4}
\orcidauthor{0000-0003-2294-4187}{Katya Gozman}{5,6}
\orcidauthor{0000-0002-8406-0136}{Vaishnav V.\ Rao}{1}
\orcidauthor{0000-0001-9269-8167}{Richard D'Souza}{7}
\orcidauthor{0000-0001-6982-4081}{Roelof S. de Jong}{8}
\affil{$^1$ Department of Astronomy, University of Michigan, 1085 S. University Ave, Ann Arbor, MI 48109-1107, USA \\
$^2$ Department of Physics and Astronomy, Tufts University, 574 Boston Ave., Medford, MA 02155 \\
$^3$ Department of Physics and Astronomy, Dartmouth College, Hanover, NH 03755, USA \\
$^4$ Departamento de Astronom\'{i}a, Universidad de La Serena, Avda. R\'{a}ul Bitr\'{a}n 1305, La Serena, Chile \\
$^5$ Kavli Institute for Particle Astrophysics and Cosmology, Stanford University, Menlo Park, CA
94025,USA \\
$^6$ Korea Astronomy and Space Science Institute, 776 Daedeok-daero, Yuseong-gu, Daejeon 34055, Republic of Korea \\
$^7$ Vatican Observatory, Specola Vaticana, V-00120, Vatican City State\\
$^8$ Leibniz-Institut f\"{u}r Astrophysik Potsdam (AIP), An der Sternwarte 16, 14482 Potsdam, Germany }

\thanks{$^\star$E-mail: \href{mailto:ericbell@umich.edu}{ericbell@umich.edu} \\
$^\dagger$ NSF Graduate Research Fellow}

\begin{abstract}

We present the largest contiguous resolved-star map of the M81 group to date, using \textit{Euclid} DR1-Foundation catalog photometry across $\sim 90\,\mathrm{deg}^2$ to map its stellar halos and tidal debris to a projected distance of 400\,kpc from M81, reaching the group's virial radius. Cross-matching with archival \textit{HST} photometry in stellar halo fields shows that a simple visible-band concentration cut ($\Delta\mu < -2.60$) on \textit{Euclid} catalog products isolates faint red giant branch stars in uncrowded areas with $\sim85$\% completeness and $\sim 90$\% purity, reaching equivalent $3\sigma$ surface brightness limits of $\mu_{V,3\sigma} \approx 30.4\text{--}32.4\,\mathrm{mag\,arcsec}^{-2}$ on $1'\text{--}10'$ scales. 
This panoramic view uncovers the previously unmapped southwestern continuation and an apparent apocenter pile-up of F8D1's $>100\,\mathrm{kpc}$ stream, revealing a visible core-to-tail color difference, while separating NGC~3077's metal-poor S-shaped tails from its metal-rich inner plumes and finding no additional coherent streams brighter than $\mu_V \approx 31\,\mathrm{mag\,arcsec}^{-2}$ across the uncrowded survey footprint. Modeling the individual stellar halos confirms M81's low-mass, metal-poor, relatively round ($b/a = 0.82 \pm 0.04$) halo, reveals that M82 retains a steep ($\alpha = -4.45 \pm 0.54$), compact stellar halo once M81's overlapping envelope is subtracted, and yields the first resolved-star detection of an outer halo around the dwarf spiral NGC~2976. All three systems fall naturally on the stellar halo mass--metallicity relation. Finally, whereas nearly half of the group's cool and cold gas resides in tidal structures, only $\sim 1\%$ of its stars reside in extended halos and tidal streams, catching M81 group halo assembly at an early stage and demonstrating the transformative reach of wide-field space-based imaging.
\end{abstract}



\section{Introduction}
\label{sec:intro}

Galaxy mergers and group interactions are key drivers of galaxy evolution, reshaping not only massive primary galaxies \citep{Toomre1972,Hopkins2009}, but also their satellites and outer envelopes as interactions unfold \citep{Barton2000,Monachesi_2019,Montero2024}.  Diffuse stellar halos and tidal debris streams preserve long-lived records of these encounters, encoding the masses, accretion times, and orbital histories of interacting and disrupted systems \citep[e.g.,][]{BullockJohnston2005,Johnston2008, Cooper2010,DSouza2018_MNRAS}. In the nearby Universe ($D \lesssim 10-20\,\mathrm{Mpc}$), resolving individual red giant branch (RGB) stars circumvents the sky-subtraction and scattered-light systematics that limit integrated surface photometry \citep[e.g.,][]{deJong2008}, reaching equivalent surface brightnesses of $\mu_V \gtrsim 31\text{--}33\,\mathrm{mag\,arcsec}^{-2}$, in addition to providing valuable constraints on metallicity and star formation history \citep[e.g.,][]{Ibata2014, Harmsen2017,Smercina2020,Harmsen2023,Bell2026}. 

Until recently, however, resolved-star studies outside the Local Group have faced a painful trade-off between angular resolution and survey area: space-based facilities such as the \textit{Hubble Space Telescope} (\textit{HST}) or the \textit{James Webb Space Telescope} (\textit{JWST}) deliver compact, stable PSFs that resolve stellar halos to deep limits with high completeness and purity but cover small fields of view \citep{Radburn-Smith2011, Monachesi2016_GHOSTS, Harmsen2017, Conroy2024}, whereas mosaics with ground-based wide-field imagers (e.g., Subaru's HyperSuprimeCam or Magellan's Megacam; \citealt{HSC}, \citealt{Megacam}) span areas measured in square degrees but suffer from atmospheric seeing that blends compact background galaxies with faint RGB stars \citep[e.g.,][]{Okamoto2015, Crnojevic2016, Smercina2020,Bell2026}.

The \textit{Euclid} mission \citep{Euclid_overview} bridges this gap by combining space-based optical resolution in the broad VIS bandpass ($I_E$, $\mathrm{FWHM} \approx 0\farcs16$; \citealt{Euclid_VIS}) with contemporaneous near-infrared NISP imaging ($Y_E, J_E, H_E$; \citealt{Euclid_NISP}) across $>0.5\,$deg$^2$ in a single pointing. Across its $\sim14{,}700$ square degree wide-field survey \citep{Euclid_WIDE}, \textit{Euclid} will deliver uniform optical--near-IR imaging and slitless spectroscopy over roughly a third of the sky.

Compared to ground-based wide-field surveys, \textit{Euclid} offers three major advantages for resolved-star astrophysics across entire galaxy groups: diffraction-limited optical resolution in VIS, optical--near-IR color leverage (informative star-by-star near the bright end and valuable for ensemble medians and population mapping across our full RGB selection), and exceptional point spread function (PSF) spatial and temporal uniformity across huge areas of sky \citep{Euclid_VIS, Cuillandre2025}. Unlike ground-based mosaics, which suffer from seeing variations across pointings and nights, \textit{Euclid}'s stable space-based PSF enables homogeneous morphological classification and uniform surface-brightness sensitivity over multi-degree scales—capabilities already demonstrated in early studies of resolved dwarf satellites \citep{Euclid_dwarfs} and the diffuse outskirts of nearby galaxies \citep[e.g., IC~10;][]{Euclid_IC10}. While dedicated efforts are underway to extract deep crowded-field PSF photometry from \textit{Euclid} images \citep{Weisz_Euclid}, we take a complementary approach --- evaluating the performance of standard \textit{Euclid} MER pipeline catalog products (see also \citealt{Hunt2025}, \citealt{Euclid_IC10}, and \citealt{Euclid_dwarfs}) to establish \textit{Euclid}'s immediate readiness for panoramic, multi-galaxy stellar halo science across the Local Volume.

At $D = 3.61\,\mathrm{Mpc}$ ($\mu_0 = 27.79\,\mathrm{mag}$), the M81 group offers a rare close-up view of a massive galaxy actively cannibalizing multiple companions. Yet its neutral gas and older stars paint sharply contrasting pictures of this encounter. Deep \ion{H}{1} maps reveal massive tidal bridges connecting the central spiral M81 ($M_* = 6.3 \times 10^{10}\,M_\odot$; all stellar masses from \citealt{Querejeta2015}), the starburst galaxy M82 ($M_* = 2.8 \times 10^{10}\,M_\odot$; projected separation $38.8\,\mathrm{kpc}$), and the disturbed dwarf NGC~3077 ($M_* = 2.3 \times 10^9\,M_\odot$), hosting regions of prominent star formation such as Holmberg~IX, the Garland and Arp's Loop \citep{Yun1994, Davidge2008, Okamoto2015, deBlok2018}. While these gaseous streamers trace recent hydrodynamical interactions, older red giant branch (RGB) stars act as collisionless tracers of the group's longer-term gravitational assembly. Resolved RGB surveys show that M81 itself possesses a surprisingly low-mass, steep, metal-poor stellar halo \citep{Monachesi2013, Harmsen2017, Smercina2020}, while ongoing tidal stripping is evidenced by huge $>50$\,kpc-long stellar streams from NGC~3077 and the gas-free ultra-diffuse galaxy F8D1 \citep{Okamoto2015, Zemaitis2023,Smercina2026} --- systems that appear totally different in the group's \ion{H}{1} morphology.

Yet existing resolved-star studies have left critical parts of this picture incomplete. Prior surveys have largely constrained M81's halo along narrow minor-axis sightlines \citep{Durrell2010,Monachesi2013,Monachesi2016_GHOSTS,Harmsen2017} or focused on the central M81--M82--NGC~3077 interaction zone and individual streams \citep{Barker2009,Okamoto2015,Okamoto2019,Smercina2020}, leaving the outer group --- including NGC~2976 and an uncontaminated far-field sky reference --- unevenly mapped. Moreover, the M81 group hosts an interacting ensemble of galaxies in markedly different stages of tidal evolution: several massive members retain coherent stellar halos, whereas two companions (NGC~3077 and F8D1) are undergoing advanced tidal disruption \citep{Okamoto2023,Zemaitis2023,Smercina2026} and are strewing stellar debris across much of the inner group. Disentangling the overlapping halos of these galaxies from widespread tidal debris requires contiguous, uniform resolved-star coverage extending well beyond the group core.

\textit{Euclid}'s panoramic, uniform observations of the M81 group, released as part of its Data Release~1 (DR1-Foundation; \citealt{DR1Foundation},\citealt{EuclidDR1_DOI}) out to the group's virial radius ($R_{200} \sim 210\text{--}315\,\mathrm{kpc}$, depending on group mass estimate), now make this possible. These data allow us to address four broad questions spanning both wide-field space-based methodology and the physical transformation of galaxies in interacting groups:
\begin{enumerate}
    \item \textit{Catalog performance for Local Volume halo science:} How effectively can standard \textit{Euclid} DR1-Foundation optical \citep{DR1VIS} and near-infrared \citep{DR1NISP} catalog products isolate faint resolved stars in sparse halo fields, where does crowding set the boundary of catalog-based work, and what effective surface brightness limits do these maps reach across dwarf-galaxy to group-halo scales?
    \item \textit{The group-wide tidal debris field:} When mapped uniformly out to $R_{\rm M81} \approx 400\,\mathrm{kpc}$, what is the full spatial extent and stellar population structure of the M81 group's tidal streams --- particularly around the actively disrupting companions NGC~3077 and F8D1 --- and do any previously missed low-surface-brightness streams emerge across the outer group?
    \item \textit{Minor-axis sightlines versus global halo structure:} Do narrow minor-axis-focused studies accurately capture the global stellar halo mass, radial profile, and metallicity of the central galaxy in an interacting group, or does a full map reveal a different picture of M81's halo geometry and accretion history?
    \item \textit{Stellar halos in lower-mass group members:} Across a factor of $>30$ in galaxy stellar mass, can wide-field mapping allow us to disentangle M82's stellar halo from M81's, and extend resolved-star halo detections down to the poorly constrained $M_* \sim 10^9\,M_\odot$ dwarf-galaxy regime in NGC~2976? How do their halos compare to isolated systems, and what do their outer profiles reveal about tidal stripping and halo assembly in an interacting group?
\end{enumerate}

In this paper, we use \textit{Euclid} DR1-Foundation observations of the M81 group to evaluate the technical performance of standard \textit{Euclid} catalog photometry for resolved stellar populations in sparse fields and map the group-wide structure of its stellar halos and streams. A critical first step is to illustrate the selection effectiveness of stars with DR1-Foundation catalog products. We do this by cross-matching with deeper \textit{HST} resolved star imaging in uncrowded fields to illustrate \textit{Euclid}'s empirical completeness, purity, and crowding behaviors in Section~\ref{sec:data}. Section~\ref{sec:map} presents the panoramic resolved-star map of the M81 group constructed using these criteria, highlights its stellar halos and tidal streams in resolved stars, and discusses the scale-dependent surface brightness limits of the survey. Section~\ref{sec:density_profiles} derives resolved-star surface mass density and metallicity stellar halo profiles for M81, M82, and NGC~2976, accounting for 2D halo geometry, masking of streams and satellites, M81's overlapping halo, and mass-scaled radial apertures. In Section~\ref{sec:discussion}, we place all three systems on the stellar halo mass--metallicity relation, interpret M82's unusually steep halo in the context of tidal stripping, and assess the assembly state of the M81 group. We summarize our conclusions in Section~\ref{sec:conclusions}.

\section{Data and Star Selection}
\label{sec:data}

\subsection{Euclid DR1-Foundation Photometry and Quality Filtering}
\label{sec:euclid_cat}

We map resolved stellar populations in the M81 group using the \textit{Euclid} Data Release~1 (DR1-Foundation; \citealt{DR1Foundation}, \citealt{EuclidDR1_DOI}) MER catalog \citep{DR1MER}, covering $\sim 90\,\mathrm{deg}^2$ within a projected radius of $6.35^\circ$ ($400\,\mathrm{kpc}$ at our adopted M81 distance of $3.61\,\mathrm{Mpc}$) centered on M81. Optical fluxes are drawn from PSF-fitted VIS photometry (\texttt{flux\_vis\_psf}; \citealt{DR1VIS}), and near-infrared fluxes are taken from VIS-prior template-fitted NISP $H_E$ photometry (\texttt{flux\_h\_templfit}; \citealt{DR1NISP}), both converted to the AB magnitude system ($m_{\mathrm{AB}} = 23.9 - 2.5\log_{10} f_{\mu\mathrm{Jy}}$). In addition to fluxes and positions, we retain a range of MER VIS morphological shape, concentration, and classification parameters, including \texttt{mumax\_minus\_mag}, \texttt{point\_like\_prob}, \texttt{ellipticity}, \texttt{fwhm}, and \texttt{kron\_radius}, to explore point-source identification at faint magnitudes.

To retain well-measured stars in moderately populated halo fields while rejecting saturated, truncated, or spurious detections, we require \texttt{spurious\_flag == 0} and \texttt{(det\_quality\_flag \& \textasciitilde 515) == 0}, together with finite, positive fluxes in both $I_E$ and $H_E$. Masking bits 1, 2, and 512 preserves sources flagged solely for benign deblending or nearby neighbors, which occur routinely in resolved stellar halos without biasing PSF fluxes or VIS concentration measurements. Likewise, requiring a finite $H_E$ measurement removes very few VIS-detected stars: because \texttt{flux\_h\_templfit} performs forced photometry anchored to VIS positional and morphological priors \citep{DR1MER, DR1NISP}, it does not impose a separate $5\sigma$ NISP detection threshold. Faint, metal-poor RGB stars well below the nominal NISP single-band limit still receive valid $H_E$ measurements, avoiding severe blue dropout; while individual $(I_E - H_E)_0$ uncertainties grow toward our adopted faint limit ($I_{E,0} = 25.65$), these unbiased forced-photometry measurements remain informative for population mapping and radial median-color profiles across the full sample.

While the width of the $I_E$ passband introduces a color dependence to the Galactic foreground extinction correction, at the $E(B-V) \sim 0.07$ typical of the M81 group and focusing on RGB stars, a color-independent correction is accurate to $\sim 0.01$\,mag. When needed, we therefore correct the observed Euclid photometry for foreground Galactic extinction using the $E(B-V)$ values (\texttt{gal\_ebv}) from the MER catalog (derived from the \citealt{Planck_dust} dust map) and bandpass extinction coefficients $R_{I_E} = 2.050$, $R_{Y_E} = 1.037$, $R_{J_E} = 0.709$, and $R_{H_E} = 0.475$. These coefficients were computed by integrating a \citet{Fitzpatrick1999} $R_V = 3.1$ extinction curve over the Euclid VIS and NISP transmission profiles \citep{Euclid_VIS,Euclid_NISP} weighted by a $T_{\mathrm{eff}} = 4250$\,K blackbody spectrum at $E(B-V) = 0.07$.

\begin{figure*}[t]
\centering
\includegraphics[width=\textwidth]{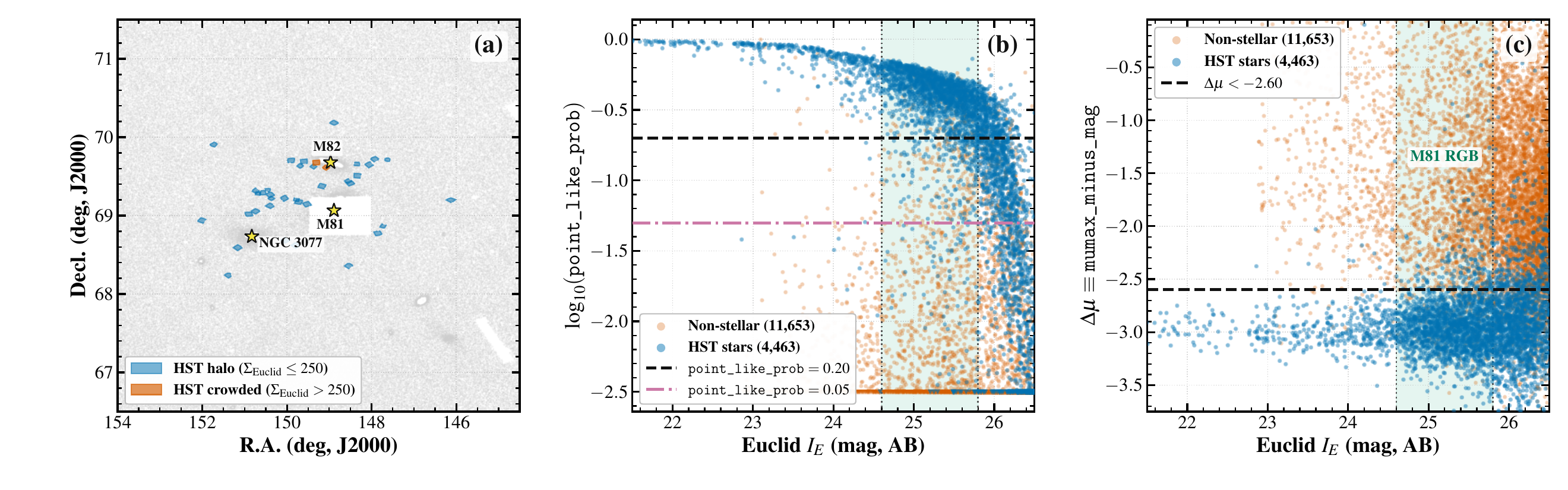}
\caption{Sky distribution and morphological star--galaxy diagnostics across the archival \textit{HST} fields. \textbf{(a)} Spatial footprint of the \textit{HST} pointings overlaid on the \textit{Euclid} DR1 survey background, separated into uncrowded halo fields ($\Sigma_{\mathrm{Euclid}} \le 250\,\mathrm{arcmin}^{-2}$; blue) and crowded inner galactic fields ($\Sigma_{\mathrm{Euclid}} > 250\,\mathrm{arcmin}^{-2}$; orange). \textbf{(b)} MER $\log_{10}(\texttt{point\_like\_prob})$ versus \textit{Euclid} $I_E$ (AB) for confirmed \textit{HST} stars (blue; $4{,}463$ sources) and non-stellar background sources (orange; $11{,}653$ sources) in uncrowded halo fields, with the shaded band marking the magnitude range needed for studying M81 group RGB stars ($24.60 \le I_E < 25.80\,\mathrm{AB}$). \textbf{(c)} VIS peak-to-total surface brightness concentration $\Delta\mu \equiv \texttt{mumax\_minus\_mag}$ versus $I_E$ for the same uncrowded halo sample.}
\label{fig:euclidsg}
\end{figure*} \vspace{0.05cm}

\subsection{Archival HST stellar catalogs}
\label{sec:hst_sample}

To characterize star--galaxy separation strategies at the faint limits needed to identify Local Volume RGB stars ($I_E \approx 24.6\text{--}25.8\,\mathrm{mag}$), we assemble a sample of resolved stars from archival \textit{Hubble Space Telescope} (\textit{HST}) ACS/WFC and WFC3 photometry spanning the M81/M82 halo and satellite system (Figure~\ref{fig:euclidsg}a). This dataset combines M81 stellar halo fields \citep{Monachesi2016_GHOSTS, Harmsen2017}, deep M82 outer-disk and halo pointings \citep{Rao2026}, and follow-up imaging of M81 group dwarf candidates \citep{Gozman2024}. All magnitudes are corrected for foreground galactic extinction \citep{Planck_dust}, using the \texttt{dustmaps} software package as an interface \citep{dustmaps}.

Prior to cross-matching, we register each archival \textit{HST} pointing onto \textit{Euclid}'s \textit{Gaia}-anchored astrometric frame (to $\lesssim 0\farcs05$ accuracy) and match sources within a $0\farcs50$ search radius. Because \textit{Euclid}'s broad VIS bandpass ($530\text{--}920\,\mathrm{nm}$) differs systematically from \textit{HST} $F814W$ as a function of stellar color, we also transform the \textit{HST} Vega magnitudes onto the \textit{Euclid} $I_E$ (AB) scale using linear color relations calibrated on bright, uncrowded matched stars. Placing both datasets onto a common $I_E$ scale prevents color-dependent bandpass offsets from artificially blurring our completeness curve near the $I_E = 25.80\,\mathrm{mag}$ selection limit.

\subsection{Morphological Star--Galaxy Separation}
\label{sec:star_selection}

Early \textit{Euclid} resolved-star studies have largely relied on the MER pipeline's probabilistic classifier \texttt{point\_like\_prob}, multi-band NISP color--color cuts, or combinations of VIS size and ellipticity parameters to isolate stars \citep[e.g.,][]{Hunt2025, Euclid_IC10, Euclid_dwarfs}. However, because the stellar luminosity function rises steeply toward fainter magnitudes, the quality of resolved stellar halo mapping at $D \approx 3.6\,\mathrm{Mpc}$ ($24.6 \le I_E < 25.8\,\mathrm{mag}$) improves substantially if high point-source completeness can be maintained across the faintest $\sim 0.5\text{--}1.0\,\mathrm{mag}$ of the survey. Accordingly, we examine the faint-end behavior of the MER morphological classifiers on our M81 \textit{HST} reference sample.

Figure~\ref{fig:euclidsg} illustrates the spatial coverage of our archival \textit{HST} fields (panel~a) and in panels~b and c compare the behavior of \texttt{point\_like\_prob} and VIS peak-to-total surface brightness concentration ($\Delta\mu \equiv \texttt{mumax\_minus\_mag}$) across magnitude in uncrowded halo fields (with the surface density of all sources $\Sigma_{\mathrm{Euclid}} \le 250\,\mathrm{arcmin}^{-2}$; defined in Section \ref{sec:sg_assessment}). In the MER pipeline, \texttt{point\_like\_prob} is derived empirically from star-to-galaxy density ratios in the $(\Delta\mu, I_E)$ plane calibrated on high-latitude fields \citep{DR1MER, Romelli2026}. Because faint compact galaxies vastly outnumber foreground stars at high Galactic latitude and the stellar concentration locus broadens with photometric noise faintward of $I_E \approx 24.5\,\mathrm{mag}$, \texttt{point\_like\_prob} is suppressed toward zero at faint magnitudes (Figure~\ref{fig:euclidsg}b). Standard probability thresholds such as $\texttt{point\_like\_prob} \ge 0.20$ therefore reject a growing fraction of genuine M81 RGB stars in the $25.3 \le I_E < 25.8\,\mathrm{mag}$ regime where star counts peak. By contrast, unresolved stars maintain a tight locus around $\Delta\mu \approx -2.95$ across the entire M81 RGB window ($24.60 \le I_E < 25.80\,\mathrm{AB}$; Figure~\ref{fig:euclidsg}c), whereas resolved background galaxies scatter to larger $\Delta\mu$.

To maximize the recovery of faint RGB stars in the M81 group where the local stellar surface density exceeds the high-latitude foreground, we sidestep the prior embedded in \texttt{point\_like\_prob} and select directly on $\Delta\mu \equiv \texttt{mumax\_minus\_mag} < -2.60$ (Figure~\ref{fig:euclidsg}c), matching the point-source locus boundary adopted in the \textit{Euclid} MER catalog validation \citep{Romelli2026, Hartley2026}. 

\subsection{Assessment of Point-Source Selection Strategies}
\label{sec:sg_assessment}

\begin{figure*}[t]
    \centering
    \includegraphics[width=\linewidth,interpolate=true]{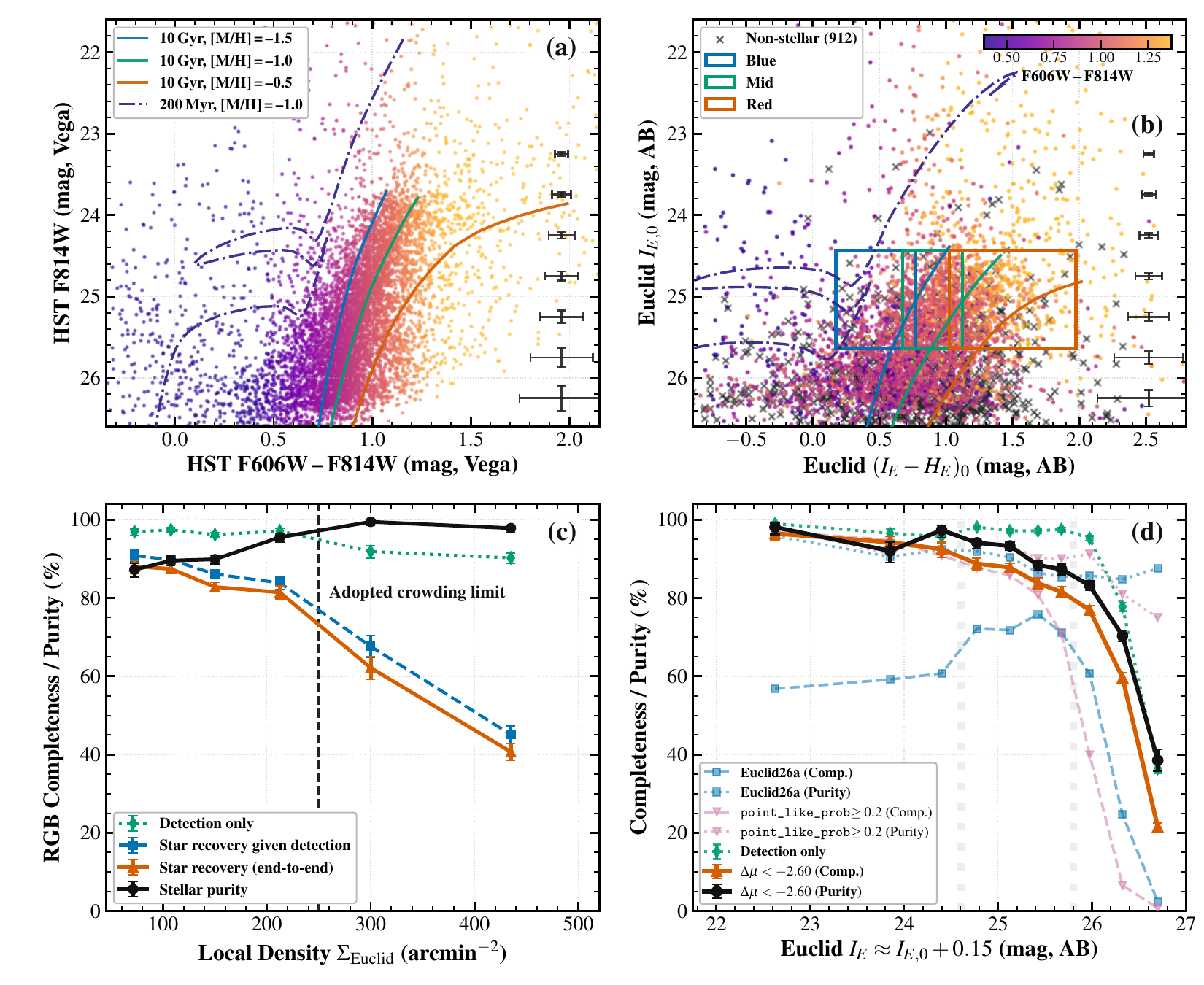}
    \caption{Assessment of \textit{Euclid} stellar photometry using \textit{HST} archival resolved star data. \textbf{(a)} \textit{HST} optical CMD of uncrowded M81 halo stars. \textbf{(b)} \textit{Euclid} $(I_E - H_E)_0$ vs.\ $I_{E,0}$ CMD of $\Delta\mu < -2.60$ point sources colored by \textit{HST} $\mathrm{F606W}-\mathrm{F814W}$, showing non-stellar contaminants ($\times$) and our Blue ($0.20$--$0.80$), Mid ($0.70$--$1.15$), and Red ($1.05$--$2.00$) RGB selection boxes ($24.45 \le I_{E,0} < 25.65$\,AB) used in Figure~\protect\ref{fig:map}. \textbf{(c)} RGB detection fraction, star-recovery completeness, and purity versus local \textit{Euclid} source density $\Sigma_{\mathrm{Euclid}}$, with the dashed line marking our $\Sigma_{\mathrm{Euclid}} = 250\,\mathrm{arcmin}^{-2}$ crowding limit. \textbf{(d)} Completeness and purity versus observed $I_E$ in uncrowded halo fields ($\Sigma_{\mathrm{Euclid}} \le 250\,\mathrm{arcmin}^{-2}$), comparing $\Delta\mu < -2.60$ against $\texttt{point\_like\_prob} \ge 0.20$ and \citet{Euclid_dwarfs}. The dotted gray lines guide the eye to the observed $I_E$ magnitude range containing the bright RGB stars analyzed in this paper. }
    \label{fig:CMD_comp}
    \vspace{0.05cm}
\end{figure*}

We now quantify the cross-matching between \textit{HST} and \textit{Euclid} photometry to characterize the performance and completeness/purity of \textit{Euclid} selections. 

\begin{figure*}[t]
    \centering
    \includegraphics[width=\linewidth,interpolate=true]{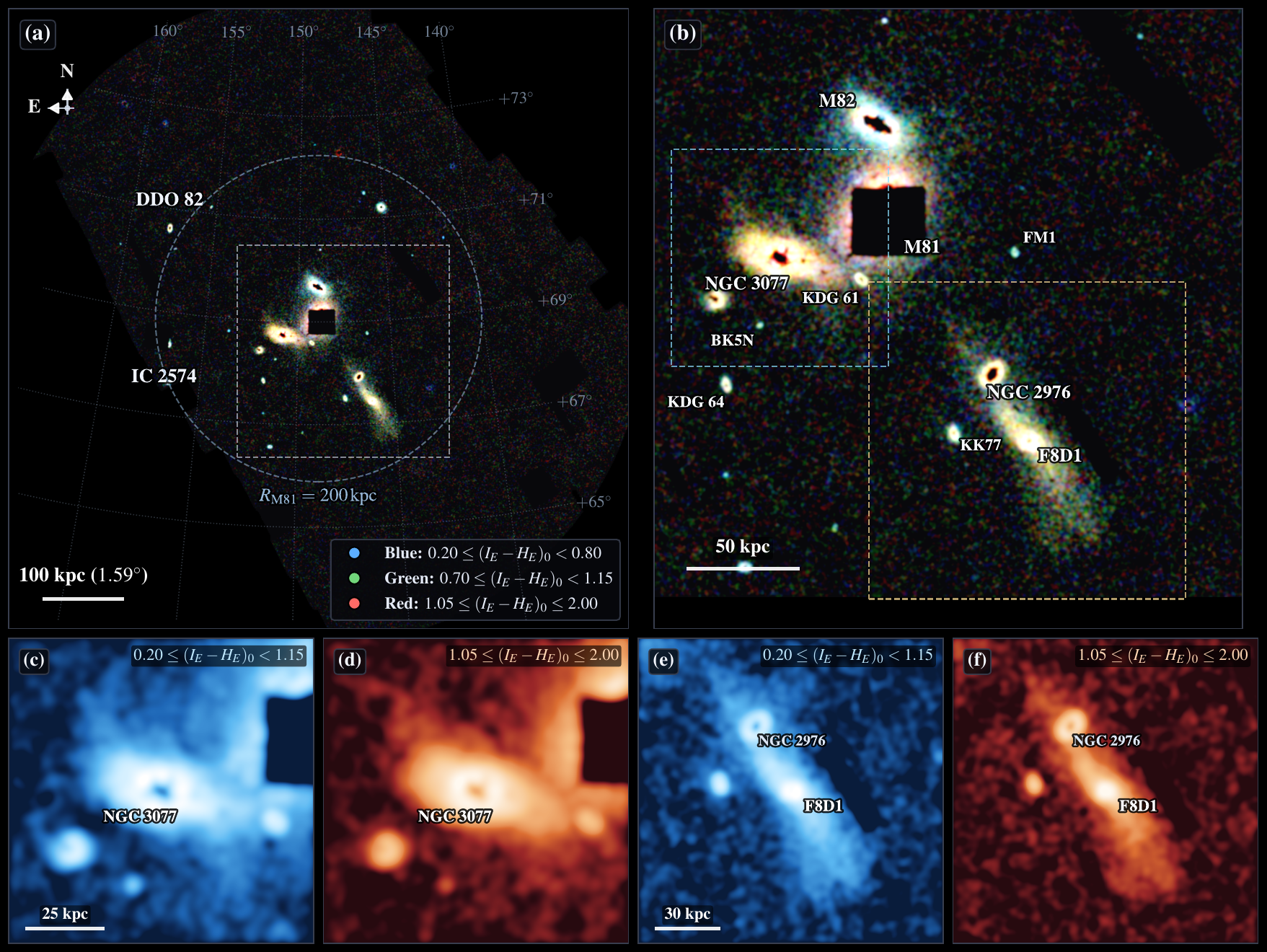}
    \caption{Panoramic resolved-star maps of the M81 group from \textit{Euclid} DR1-Foundation ($24.45 \le I_{E,0} < 25.65\,\mathrm{AB}$, $\Delta\mu < -2.60$), shown in a Lambert azimuthal equal-area projection centered on M81 ($D = 3.61\,\mathrm{Mpc}$; $1' = 1.05\,\mathrm{kpc}$). \textbf{(a)} $760 \times 760\,\mathrm{kpc}$ three-color composite ($\mathrm{asinh}$ stretch) built from overlapping color slices reflecting metal-poor Blue ($0.20 \le (I_E - H_E)_0 < 0.80$), intermediate Mid ($0.70 \le (I_E - H_E)_0 < 1.15$), and metal-rich Red ($1.05 \le (I_E - H_E)_0 \le 2.00$) RGB stars smoothed with a $\sigma = 0.65'$ Gaussian kernel, showing a circle at 200\,kpc projected radius, and the group core zoom footprint.  \textbf{(b)} $260 \times 260\,\mathrm{kpc}$ zoom-in of the interacting group core ($\sigma = 0.60'$), highlighting M81, M82, NGC\,3077, NGC\,2976, the F8D1 tidal stream, some known dwarf satellites (FM1, KK77, KDG\,64, KDG\,61, and BK5N), and the stream cutout boxes. The region containing the main body of M81 has no MER catalog products. \textbf{(c, d)}~Bottom-left pair: $96 \times 96\,\mathrm{kpc}$ cutouts centered on NGC\,3077 comparing the combined metal-poor/intermediate selection (c) against the metal-rich selection (d). \textbf{(e, f)}~Bottom-right pair: $140 \times 140\,\mathrm{kpc}$ cutouts centered on F8D1 and its $>100\,\mathrm{kpc}$ tidal stream in the metal-poor/intermediate (e) and metal-rich (f) selections, illustrating a visible core-to-tail color difference. Panels~(c)--(f) all use matched $\sigma = 1.50'$ Gaussian smoothing and a two-stage high-dynamic-range stretch.}
    \label{fig:map}
    \vspace{0.05cm}
\end{figure*}

Panels (a) and (b) of Figure~\ref{fig:CMD_comp} compare the foreground-extinction-corrected \textit{HST} optical color--magnitude diagram (CMD) with the corresponding \textit{Euclid} $((I_E - H_E)_0, I_{E,0})$ CMD for matched point sources in uncrowded halo fields, color-coded by extinction-corrected \textit{HST} $\mathrm{F606W} - \mathrm{F814W}$ color. Isochrones from the Padova stellar population synthesis models\footnote{\url{http://stev.oapd.inaf.it/cmd}} are overlaid, using the PARSEC evolutionary tracks version 1.2S \citep{Bressan2012}, illustrating the RGB color range for $\sim10$\,Gyr populations across a range of metallicities, alongside a $[\mathrm{M/H}]=-1.0$, 200\,Myr isochrone indicating the locus of young stars in M81's \ion{H}{1} tidal debris. The tip of the RGB spans $I_{E,0} \approx 24.45$--$24.8$\,AB depending on color, owing to the width of the $I_E$ bandpass. Because individual $(I_E - H_E)_0$ uncertainties increase toward fainter magnitudes as NISP $H_E$ noise grows, we adopt a wide color selection ($0.20 \le (I_E - H_E)_0 < 2.00$) over $24.45 \le I_{E,0} < 25.65$\,AB so that faint RGB stars are not scattered out of the sample while ensemble color trends remain intact. For the three-color composite map in Figure~\ref{fig:map}, we subdivide this window into three overlapping color bins so that stellar populations transition smoothly across channels without sharp binning artifacts.

To define crowding and data-quality artifacts purely from \textit{Euclid} observables, we measure within $15''$ apertures around every source both the surface density of unflagged \textit{Euclid} detections ($\Sigma_{\mathrm{Euclid}}$) and the local fraction of detections carrying deblending or quality flags ($f_{\mathrm{flagged}}$), which isolates bright-star glare halos and mosaic edges where low $\Sigma_{\mathrm{Euclid}}$ reflects local masking rather than genuinely sparse halo fields. Panel~(c) of Figure~\ref{fig:CMD_comp} evaluates our $\Delta\mu<-2.60$ star selection against the matched \textit{HST} sample across $24.60 \le I_E < 25.80$\,AB (observed, foreground-extinction-uncorrected magnitudes) as a function of the local \textit{Euclid}-only environment metrics $\Sigma_{\mathrm{Euclid}}$ and $f_{\mathrm{flagged}}$:
\begin{itemize}
\item \textbf{Uncrowded regime ($\Sigma_{\mathrm{Euclid}} \le 250\,\mathrm{arcmin}^{-2}$):} Within $55 \le \Sigma_{\mathrm{Euclid}} \le 250\,\mathrm{arcmin}^{-2}$ and $f_{\mathrm{flagged}} \le 0.20$ (excluding compact star clusters with $\Sigma_{\mathrm{HST}} > 200\,\mathrm{arcmin}^{-2}$), positional detection stays nearly constant at $\sim 97\%$, yielding an end-to-end RGB completeness of $\sim 81\%\text{--}88\%$. Over the same density range, stellar purity rises smoothly from $\sim 87\%$ at the low-density end of the \textit{HST} overlap ($\Sigma_{\mathrm{Euclid}} \approx 55\,\mathrm{arcmin}^{-2}$) to $\sim 96\%$ near the upper crowding boundary as M81 halo stars increasingly outnumber the near-uniform floor of foreground Milky Way stars and compact background galaxies.
\item \textbf{Crowded regime ($\Sigma_{\mathrm{Euclid}} > 250\,\mathrm{arcmin}^{-2}$):} Above $\Sigma_{\mathrm{Euclid}} = 250\,\mathrm{arcmin}^{-2}$, overlapping PSFs broaden VIS light profiles across the $\Delta\mu < -2.60$ threshold, causing end-to-end RGB completeness to drop steeply (falling to $\sim 62\%$ over $250\text{--}350\,\mathrm{arcmin}^{-2}$ and $\sim 41\%$ above $350\,\mathrm{arcmin}^{-2}$) while stellar purity remains $\gtrsim 98\%$. We therefore adopt $\Sigma_{\mathrm{Euclid}} = 250\,\mathrm{arcmin}^{-2}$ as our crowding threshold, marking where inner galactic profiles become completeness-limited rather than contamination-limited.
\end{itemize}
Because the \textit{HST} footprints lie within M81's stellar halo, they do not sample the true far field. In those sparser outer regions, sample purity naturally declines as the density of M81 group RGB stars dwindles, eventually leaving a background composed of foreground stars and unresolved galaxies. Because of the uniformity of \textit{Euclid}'s space-based PSF, statistical background subtraction removes both components, while our uncertainty budget empirically captures the background's spatial variance and clustering (Appendix~\ref{app:sensitivity}).

Panel~(d) of Figure~\ref{fig:CMD_comp} compares the magnitude-dependent completeness and stellar purity of our $\Delta\mu < -2.60$ selection in uncrowded halo fields ($55 \le \Sigma_{\mathrm{Euclid}} \le 250\,\mathrm{arcmin}^{-2}$) against two representative literature approaches: a standard pipeline probability cut ($\texttt{point\_like\_prob} \ge 0.20$) and the permissive probability plus $(I_E - H_E)_0$--$(Y_E - H_E)_0$ color--color polygon cut of \citet{Euclid_dwarfs} ($\texttt{point\_like\_prob} > 0.05$ plus color--color box). To measure stellar purity cleanly without edge effects, we evaluate only \textit{Euclid} candidates located $\ge 4\farcs5$ inside an \textit{HST} field boundary (and with $I_E \ge 22.85$\,AB in the GHOSTS fields to avoid their bright saturation cutoff), counting a candidate as a confirmed star if it matches any \textit{HST} point source within $0\farcs50$. Tightening the match radius to $0\farcs25$ and requiring $|I_E - I_{E,\mathrm{HST}}| < 0.75\,\mathrm{mag}$ (or evaluating $3''$-shifted random-offset catalogs) changes the inferred purity across the uncrowded regime by $< 0.2\%$ (and $< 0.4\%$ in the random-offset test), confirming that chance alignments are negligible.

Panel~(d) shows that in the uncrowded regime, selecting directly on $\Delta\mu < -2.60$ provides the best balance of faint-end completeness, broad population coverage, and spatial uniformity (all cuts respond similarly to crowding, not shown for clarity). With the exception of the \citet{Euclid_dwarfs} selection (which loses stars owing to the color--color selection), all selections are largely interchangeable brightward of $I_E\lesssim25$. Fainter than this limit, the completeness of the $\Delta\mu<-2.60$ selection is $10\text{--}20\%$ higher than alternative selections, with comparable purity. Even in sparser outer fields where faint-end galaxy contamination lowers the absolute purity, \textit{Euclid}'s stable PSF keeps that leakage rate uniform across the mosaic.

Because our morphological star--galaxy separation ($\Delta\mu < -2.60$) and environment masks ($\Sigma_{\mathrm{Euclid}} \le 250\,\mathrm{arcmin}^{-2}$, $f_{\mathrm{flagged}} \le 0.20$) rely solely on single-band VIS MER parameters, point-source classification avoids multi-band detection-threshold variations and applies uniformly across the M81 group (and, by extension, the wider \textit{Euclid} survey) footprint. Requiring positive $H_E$ forced photometry removes very few faint VIS point sources --- as borne out by our $\sim 81\%\text{--}88\%$ end-to-end RGB completeness --- and provides the $(I_E - H_E)_0$ colors used for our RGB selection window, three-color map channels, and metallicity profiles.

\section{A Panoramic Map of Resolved Stellar Populations in the M81 Group}
\label{sec:map}

Figure~\ref{fig:map} presents our resolved RGB ($24.45 \le I_{E,0} < 25.65\,\mathrm{AB}$) stellar density maps of the M81 group in a Lambert azimuthal equal-area projection centered on M81 ($1' = 1.05\,\mathrm{kpc}$). In Panel~(a), the $760 \times 760\,\mathrm{kpc}$ three-color mosaic captures the spatial distribution of metal-poor (blue), intermediate-metallicity (green), and metal-rich (red) RGB stars (defined in Figure~\ref{fig:CMD_comp}) out to $R_{\rm M81} \approx 400\,\mathrm{kpc}$. Because the M81 group is an unvirialized, actively interacting system, its total halo mass remains uncertain, with dynamical estimates ranging from $M_{200} \approx 1.0 \times 10^{12}\,M_\odot$  to $3.5 \times 10^{12}\,M_\odot$  \citep{Karachentsev2002,Karachentsev2006,Makarov2011}. For $H_0 = 70\,\mathrm{km\,s^{-1}\,Mpc^{-1}}$, these correspond to $R_{200} \sim 210\text{--}315\,\mathrm{kpc}$, meaning our panoramic footprint spans the group out to its virial radius. Across this footprint, the diffuse stellar envelopes of the central galaxies transition smoothly into a remarkably uniform foreground/background field ($\bar{\Sigma}_{\rm bg} = 1.26 \pm 0.04\,\mathrm{arcmin}^{-2}$) beyond $R_{\rm M81} \gtrsim 190\,\mathrm{kpc}$.

The deepest existing ground-based resolved-star dataset in the M81 region is the Subaru/Hyper Suprime-Cam (HSC) map of \citet{Smercina2020}, which covers $\sim 2.5\,\mathrm{deg}^2$ (two HSC pointings) in $gri$ to $r_{5\sigma} \sim 26.5$ with $\sim 0\farcs7$ seeing. Within their overlapping footprint (only $\sim 7\%$ of the \textit{Euclid} map), the visual appearance and effective depth of the two maps are remarkably comparable (Figure~\ref{fig:map}; \textit{cf.} Figure~14 of \citealt{Smercina2020}), despite reflecting differing observational trade-offs. Because \textit{Euclid}'s depth and star--galaxy selection restrict our attention to the upper $\sim 1.2\,\mathrm{mag}$ of the RGB, \textit{Euclid} experiences larger Poisson fluctuations on arcminute scales ($L \lesssim 4'$; Appendix~\ref{app:sensitivity}), yielding a $3\sigma$ detection limit of $\mu_{V,3\sigma} = 30.4\,\mathrm{mag\,arcsec}^{-2}$ on $1'\times 1'$ dwarf/stream scales. However, \textit{Euclid}'s space-based star--galaxy separation eliminates pointing-to-pointing seeing variations and suppresses compact background galaxies, transitioning on larger scales toward a uniform background governed increasingly by the angular clustering of unresolved galaxies. On $10'\times 10'$ ($10.5\,\mathrm{kpc}$) halo scales, this reaches $\mu_{V,3\sigma} = 32.4\,\mathrm{mag\,arcsec}^{-2}$ --- comparable in effective depth to the deepest available Subaru/HSC datasets while providing unprecedented large-scale uniformity and spatial coverage, limited only by \textit{Euclid}'s DR1 footprint and one's enthusiasm for catalog downloading.

Panel~(b) zooms into the central $260 \times 260\,\mathrm{kpc}$ interacting core, capturing M81, M82, NGC~3077, NGC~2976, and their surrounding dwarf satellites in a single contiguous view. In the high-surface-brightness inner regions of M81, M82, and NGC~3077, stellar densities exceed our $\Sigma_{\rm Euclid} = 250\,\mathrm{arcmin}^{-2}$ crowding limit, producing apparent central depressions where blended VIS profiles fail the $\Delta\mu < -2.60$ point-source cut (and the single MER processing tile containing M81's core is absent from the DR1-Foundation release). Immediately outside this crowding boundary, however, the map reveals clear stellar-population contrasts across both the more coherent stellar halos and the group's tidal debris.

Focusing first on the stellar halos of the largest group members without signs of tidal disruption in stars (M81, M82, NGC~2976), we find that M81's stellar halo ($R \lesssim 40\,\mathrm{kpc}$) stands out prominently in the intermediate and red RGB channels, reflecting its relatively metal-rich halo ($[\mathrm{M/H}] \approx -1.2$; \citealt{Harmsen2017}; Section~\ref{sec:m81_halo}). In contrast, the outer envelope of M82 appears noticeably bluer, signaling more metal-poor outer stellar populations (Section~\ref{sec:m82_halo}), whereas NGC~2976 shows a diffuse envelope of metal-poor RGB stars (see Section~\ref{sec:ngc2976}).

In contrast, as illustrated in panels~(c) and (d), NGC~3077 exhibits a well-defined S-shaped stellar tidal stream whose morphology differs markedly from that of its \ion{H}{1} gas streams \citep{Yun1994, Okamoto2015,Okamoto2023}. While deep ground-based Subaru/HSC imaging previously identified this S-shaped feature and inferred a radial metallicity gradient \citep{Okamoto2023}, faint background-galaxy contamination limited 2D population mapping in the outer tails. With \textit{Euclid}'s substantially reduced background-galaxy contamination clarifying the full scale and structure of the stream across a similar $\gtrsim 90\,\mathrm{kpc}$ north--south extent, Panels~(c) and~(d) provide a much sharper 2D view of the contrast between the metal-poor tidal tails and the more metal-rich inner tidal debris: while the metal-rich red RGB stars are concentrated in the dense, inner east--west tidal plumes emerging from NGC~3077 with only a hint of an S-shape, the bluer metal-poor/intermediate stars trace the expansive, coherent S-shaped envelope across the entire field. Resolving this population gradient across the stripped debris field places strong constraints on dynamical models seeking to reconstruct the M81 group's interaction history \citep{Yun1999, Okamoto2023}.

While \citet{Zemaitis2023} mapped the northeastern extension of F8D1's tidal stream in detail, reaching an effective surface brightness sensitivity of $\mu_V \sim 31\,\mathrm{mag\,arcsec^{-2}}$ \citep{Zemaitis2023,Smercina2026}, their Subaru/HSC survey footprint terminated just south of F8D1's main body. Our wider coverage reveals for the first time the full southwestern continuation of the debris (Panels (a), (b), (e), and (f) of Figure~\ref{fig:map}). In this previously unmapped region, the stream visibly fans out and terminates in a relatively sharp outer edge, a morphology characteristic of tidal debris piling up near an orbital apocenter \citep[e.g.,][]{Johnston2008}. Furthermore, Panels~(b), (e), and~(f) reveal a red-to-blue color difference extending from F8D1's core into its southwestern tail that was not apparent in the inner stream alone \citep{Zemaitis2023}: whereas the inner $\sim 30\,\mathrm{kpc}$ envelope is dominated by redder RGB stars, the outer southwestern extension shifts toward bluer colors, consistent with earlier stripping of F8D1's less-enriched outer stellar population prior to more recent central star formation \citep{Smercina2026}. A detailed quantitative analysis of the southwestern stream's morphology, stellar population gradients, and orbital constraints will be presented in a future paper.

The broad and sensitive \textit{Euclid} coverage also permits a search for prominent structure in areas not yet mapped from the ground. Known low-mass satellites, including FM1, KK77, KDG~64, KDG~61, and BK5N, are recovered as compact stellar overdensities. Visual inspection and smoothed residual searches across the uncrowded $R < 400\,\mathrm{kpc}$ footprint find no previously unknown coherent tidal streams brighter than $\mu_V \approx 31\,\mathrm{mag\,arcsec}^{-2}$ on several-arcminute scales (comparable to F8D1's tail), indicating that the dominant ongoing stellar stripping in the group is confined to the central triplet and F8D1.

\section{Stellar Halo Density Profiles}
\label{sec:density_profiles}

Unlike NGC~3077 and F8D1, whose outer bodies are actively dissolving into tidal streams, M81, M82, and NGC~2976 retain coherent stellar halos. Yet our panoramic map underscores how closely these envelopes overlap with surrounding tidal debris and satellites --- a complexity that narrower, pencil-beam surveys could only partially account for. Leaning on \textit{Euclid}'s wide, uniform coverage to mask localized substructure, anchor the background at large radii, and deblend overlapping halo components morphologically, we now quantify the radial density and metallicity profiles of all three systems (see Table~\ref{tab:halo_profiles}).  

\subsection{Fitting halo structures and estimating metallicities} \label{subsec:struc_fit}

Because accreted stellar halos are heavily outnumbered by \textit{in-situ} disk and bulge stars at small radii \citep{Pillepich2015,Monachesi_2016_Auriga} and are often difficult or impossible to detect at very large radii even with resolved stars, our previous studies of Milky Way--mass galaxies quantify halo masses and metallicities within a projected minor-axis annulus of $R_{\min} \in [10, 40]\,\mathrm{kpc}$ \citep[e.g.,][]{Harmsen2017, Smercina2020,Gozman2023,Bell2026}. However, because lower-mass galaxies host more compact accreted halos, applying a fixed $10\text{--}40\,\mathrm{kpc}$ metric aperture systematically underestimates both halo mass and metallicity at low galaxy mass (Appendix~\ref{app:haloscale}). There, we show that scaling halo apertures with a factor that scales roughly with the expected virial radius of the system ($R_{\rm vir} \propto M_{200}^{1/3} \propto M_*^{1/4}$) captures a uniform fraction of the accreted material. 
Specifically, we quantify halo masses in the virial-scaled minor-axis radial range $R_{\min} \in [10f, 40f]\,\mathrm{kpc}$ and metallicities in $R_{\min} \in [25f, 35f]\,\mathrm{kpc}$, where $f \equiv (M_*/3 \times 10^{10}\,M_\odot)^{1/4}$ (using $M_* = 6.3 \times 10^{10}$, $2.8 \times 10^{10}$, and $1.8 \times 10^9\,M_\odot$ for M81, M82, and NGC~2976 from \citealt{Querejeta2015}). In terms of the circularized equivalent radius $R_{\rm eq} = \sqrt{ab} = R_{\min}/\sqrt{q} = \sqrt{q}\,R_{\rm maj}$ (where $q \equiv b/a$ and $\mathrm{PA}$ denote the axis ratio and position angle), this mass aperture corresponds to $R_{\rm eq} \in [10f/\sqrt{q}, 40f/\sqrt{q}]$; integrating $\Sigma_*(R_{\rm eq})$ over $2\pi R_{\rm eq}\,dR_{\rm eq}$ yields the mass-scaled aperture halo mass $M_{*,10\text{--}40}^{\mathrm{scaled}}$ (and median metallicity $[\mathrm{M/H}]_{30}^{\mathrm{scaled}}$), which reduces to the standard $10\text{--}40\,\mathrm{kpc}$ and $30\,\mathrm{kpc}$ GHOSTS metrics for roughly Milky Way mass galaxies.

Using the uncrowded RGB star sample defined in Section~\ref{sec:data}, we first measure each galaxy's outer halo axis ratio $q$ and position angle $\mathrm{PA}$. To do so, we bin the RGB stars onto a $1'\times1'$ grid, masking out crowded galactic centers, satellites, and tidal streams, and fit a 2D elliptical power-law surface density profile plus background using a Poisson likelihood sampled with \texttt{emcee} \citep{Foreman-Mackey_2013}. Because M81 and M82 overlap in projection, we fit their 2D shapes iteratively in two passes, modeling and subtracting M82's outer halo when fitting M81, and vice versa. NGC~2976 is treated differently; its outskirts overlap so heavily with F8D1 that we fix its $\mathrm{PA}$ and $q$ to its $S^4G$ disk values. While this 2D parametric fit recovers the global halo orientation and flattening $(q, \mathrm{PA})$ in the presence of irregular masks and overlapping neighbors, we do not adopt its marginalized power-law normalization to measure stellar halo masses, as such a global fit can be biased by unrecognized, unmasked azimuthal substructure or tidal debris. Instead, we use the 2D fit solely to fix the halo geometry, and construct 1D radial profiles along elliptical annuli by taking the median surface density across azimuthal sectors --- an approach that limits the impact of overdensities localized in azimuth. For M82 and NGC~2976, we subtract M81's overlapping halo pixel-by-pixel in both density and color: we predict M81's local star counts from its 12-sector power-law fit, and distribute those counts across RGB color bins by shifting M81's empirical background-subtracted color distribution (measured at $R_{\rm eq} = 25\text{--}75\,\mathrm{kpc}$) to match its radial median color gradient. Surface density uncertainties combine azimuthal sector-to-sector scatter (standard error of the median across sectors, where applicable), area-to-area sky-background variations, 2D M81-subtraction model uncertainties, and a $20\%$ stellar-population mass-to-light calibration uncertainty in quadrature.

To convert background-subtracted RGB counts into $\Sigma_*$ and map median colors onto total metallicity $[\mathrm{M/H}]$, we forward-model synthetic $10\,\mathrm{Gyr}$ PARSEC stellar populations spanning $-2.2 \le [\mathrm{M/H}] \le -0.5$ using a Kroupa initial mass function, a surviving-to-initial stellar mass fraction $f_{\rm surv} = 0.58$, and our empirical magnitude-dependent completeness and photometric error measurements. Within each radial bin, we measure the background-subtracted median $(I_E - H_E)_0$ color across the full $24.45 \le I_{E,0} < 25.65$\,AB RGB selection, thereby maximizing the number of stars per bin so that medians remain well measured despite growing per-star $H_E$ scatter at the faint end, by subtracting the area-normalized background color histogram (and, for M82 and NGC~2976, M81's predicted color histogram) from the observed color histogram. Color uncertainties combine Poisson shot noise, bootstrap uncertainties from background color subtraction, and azimuthal sector-to-sector dispersion in quadrature. The right-hand axes of the color profile panels map these background-subtracted median $(I_E - H_E)_0$ values directly onto $[\mathrm{M/H}]$ by interpolating our forward-modeled $10\,\mathrm{Gyr}$ color--metallicity relation, which explicitly accounts for our magnitude-dependent photometric error distribution; adopting younger halo ages ($6\text{--}8\,\mathrm{Gyr}$) would shift the inferred metallicities upward by $\sim 0.1\,\mathrm{dex}$, which is included within our $0.15\,\mathrm{dex}$ color--metallicity systematic uncertainty (Section~\ref{sec:disc_mh_relation}).


\begin{table*}[t]
\centering
\caption{Summary of Stellar Halo Geometries, Power-Law Density Profiles, Masses, and Metallicities}
\label{tab:halo_profiles}
\setlength{\tabcolsep}{5.2pt}
\renewcommand{\arraystretch}{1.18}
\begin{tabular}{lccccccc}
\toprule
Galaxy & $M_*$\textsuperscript{a} & Halo $(q, \mathrm{PA})$\textsuperscript{b} & Scaled $R_{\rm eq}$\textsuperscript{c} & Fit Range & $\alpha_{\rm halo}$ & $M_{*,10\text{--}40}^{\mathrm{scaled}}$ & $[\mathrm{M/H}]_{30}^{\mathrm{scaled}}$\textsuperscript{\,\,d} \\
 & ($10^{10}\,M_\odot$) & (deg) & (kpc) & (kpc) & & ($10^8\,M_\odot$) & (dex) \\
\midrule
M81 (12-sector) & $6.3$ & $(0.82 \pm 0.04, 158^\circ \pm 10^\circ)$ & $13.3\text{--}53.1$ & $18.0\text{--}105$ & $-3.10 \pm 0.21$ & $3.92^{+0.52}_{-0.46}$ & $-1.29 \pm 0.04$ \\
M81 (minor axis) & $6.3$ & $(0.82 \pm 0.04, 158^\circ \pm 10^\circ)$ & $13.3\text{--}53.1$ & $21.2\text{--}79.8$ & $-2.91 \pm 0.25$ & $2.57^{+0.31}_{-0.27}$ & $-1.33 \pm 0.05$ \\
M82 (M81-sub.)\textsuperscript{e} & $2.8$ & $(0.59 \pm 0.03, 62^\circ \pm 2^\circ)$ & $12.8\text{--}51.0$ & $10.4\text{--}38.8$ & $-4.45 \pm 0.54$ & $0.38^{+0.08}_{-0.06}$ & $-1.55 \pm 0.13$ \\
NGC~2976 (NW)\textsuperscript{f} & $0.18$ & $(0.60, 146^\circ)$ & $6.4\text{--}25.7$ & $6.6\text{--}18.5$ & $-2.33 \pm 0.39$ & $0.17^{+0.03}_{-0.02}$ & $-1.37 \pm 0.05$ \\
\bottomrule
\end{tabular}
\begin{flushleft}
\footnotesize
\textsuperscript{a}Total galaxy stellar masses adopted from \citet{Querejeta2015} ($S^4G\ 3.6\,\mu\mathrm{m}$). Stellar mass uncertainties are $\sim0.15$\,dex. \\
\textsuperscript{b}Outer-halo axis ratio and position angle from our 2D masked Poisson fits; quoted errors reflect systematic variations across masking and azimuthal-subset tests. NGC~2976 is fixed to its $S^4G$ disk geometry.\\
\textsuperscript{c}Mass-scaled minor-axis halo aperture $R_{\min} \in [10f, 40f]\,\mathrm{kpc}$ with $f = (M_*/3 \times 10^{10}\,M_\odot)^{1/4}$ (Appendix~\ref{app:haloscale}), expressed in circularized equivalent radius $R_{\rm eq} = R_{\min}/\sqrt{q}$ over which $M_{*,10\text{--}40}^{\mathrm{scaled}}$ is integrated.\\
\textsuperscript{d}Outer-halo metallicity $[\mathrm{M/H}]_{30}^{\mathrm{scaled}}$ measured in the mass-scaled $R_{\min} \in [25f, 35f]\,\mathrm{kpc}$ aperture using our $10\,\mathrm{Gyr}$ PARSEC calibration, or in the outermost detected radial bin where the profile drops below our color $\mathrm{S/N}$ threshold inside $25f$.\\
\textsuperscript{e}Because M82's steep M81-subtracted profile drops below our color $\mathrm{S/N}$ cut inside $R_{\min} \in [25f, 35f]\,\mathrm{kpc}$, $[\mathrm{M/H}]_{30}^{\mathrm{scaled}}$ lists our outermost detected bin at $R_{\rm eq} = 20.9\,\mathrm{kpc}$ (compare $[\mathrm{M/H}] = -1.42 \pm 0.04$ at $R_{\rm eq} = 14.8\,\mathrm{kpc}$).\\
\textsuperscript{f}NGC~2976 transitions at $R_{\rm eq} = 6.6\,\mathrm{kpc}$ from a steep outer disk ($\alpha_{\rm disk} = -4.93 \pm 0.24$ across $R_{\rm eq} = 2.2\text{--}6.6\,\mathrm{kpc}$) to the outer halo listed above.
\end{flushleft}
\end{table*}

\begin{figure*}[t]
\centering
\includegraphics[width=\textwidth]{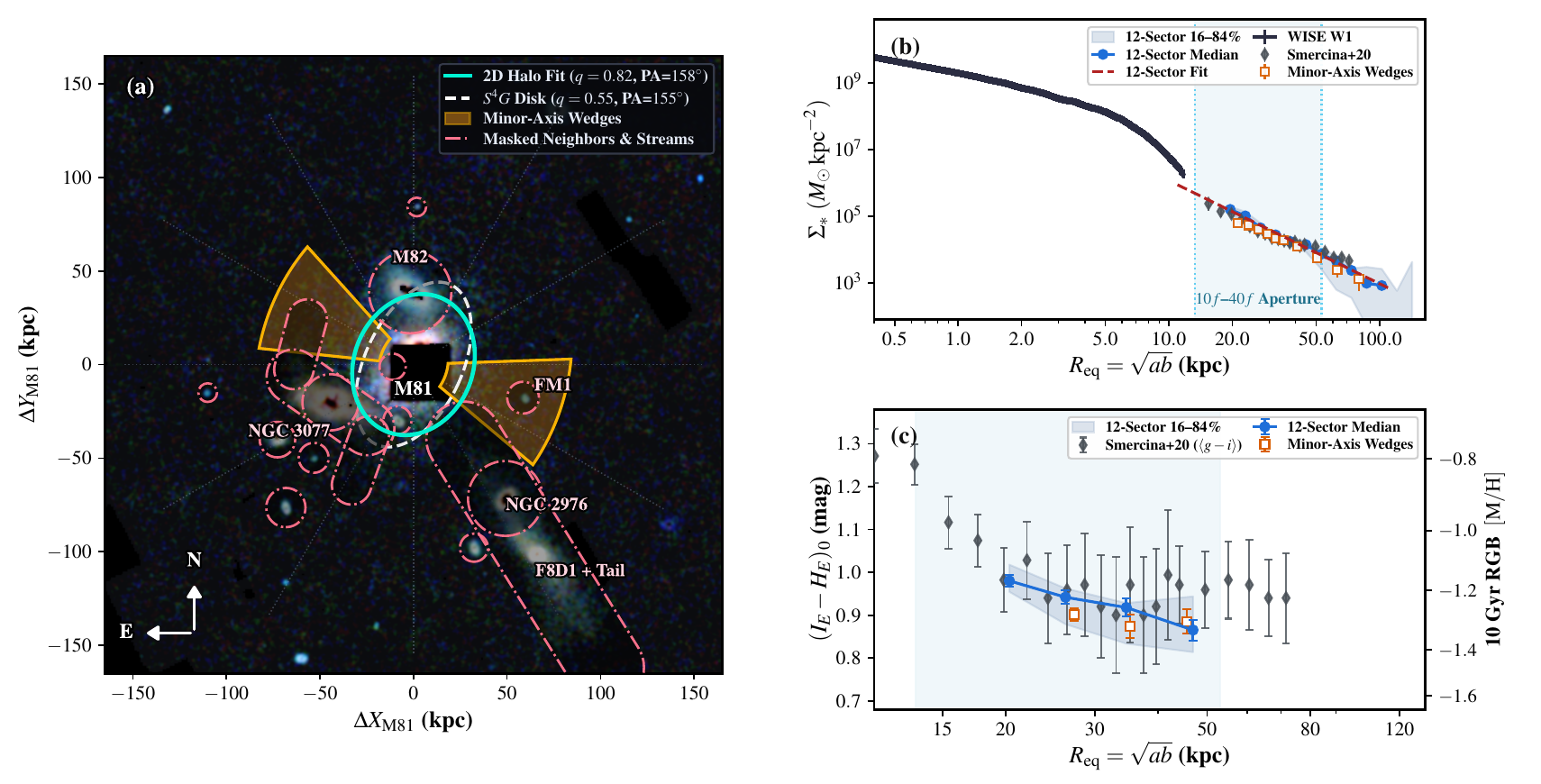}
\caption{The properties of M81's stellar halo.
\textbf{(a)}~\textit{Euclid} RGB density map centered on M81, comparing the 2D-fitted outer-halo ellipse ($q = 0.82$, $\mathrm{PA} = 158^\circ$; solid cyan) and the $S^4G$ disk ($q = 0.55$, $\mathrm{PA} = 155^\circ$; dashed white) at $R_{\rm eq} = 35\,\mathrm{kpc}$, alongside the 12 azimuthal sectors (dark gray), trimmed minor-axis wedges (amber), and masked neighbors and tidal streams (dash-dotted pink).
\textbf{(b)}~Stellar mass surface density profile $\Sigma_*(R_{\rm eq})$ combining WISE~W1 photometry (dark curve), \citet{Smercina2020} minor-axis detections (gray diamonds), the \textit{Euclid} 12-sector median (blue circles; 16th--84th percentile azimuthal scatter shaded), \textit{Euclid} minor-axis wedges (open orange squares), and the 12-sector power-law fit over $R_{\rm eq} = 18\text{--}105\,\mathrm{kpc}$ ($\alpha = -3.10 \pm 0.21$; dashed red). Shaded blue marks the mass-scaled halo aperture ($R_{\min} \in [10f, 40f]\,\mathrm{kpc}$). 
\textbf{(c)}~Median $(I_E - H_E)_0$ color (left axis) and $10\,\mathrm{Gyr}$ PARSEC $[\mathrm{M/H}]$ (right axis) for the \textit{Euclid} 12-sector median (blue circles), \textit{Euclid} minor-axis wedges (open orange squares), and \citet{Smercina2020} minor-axis fields (gray diamonds). Note that the \citealt{Smercina2020} color profile extends one bin farther out because their deeper Subaru imaging samples further down the RGB along the minor axis, maintaining higher color $\mathrm{S/N}$ at $R_{\rm eq} \approx 80\,\mathrm{kpc}$. }
\label{fig:m81_triptych}
\end{figure*}

\subsection{The Global Stellar Halo of M81}
\label{sec:m81_halo}

Figure~\ref{fig:m81_triptych} and Table~\ref{tab:halo_profiles} summarize the global properties of M81's stellar halo. \textit{Euclid}'s wide-field coverage allows us to measure the 2D halo geometry directly across $R_{\rm eq} = 20\text{--}60\,\mathrm{kpc}$ rather than assuming a fixed flattening: while the halo major axis remains aligned with the $S^4G$ disk ($\mathrm{PA} = 158^\circ \pm 10^\circ$ versus $155^\circ$), the outer stellar halo is substantially rounder ($q = 0.82 \pm 0.04$) than both M81's disk ($q_{\rm disk} = 0.55$) and the $q = 0.6 \pm 0.1$ flattening found in earlier pencil-beam analyses \citep[e.g.,][]{Harmsen2017}. Taking the median across 12 azimuthal sectors then marginalizes over localized tidal debris across all $360^\circ$ without restricting the measurement to narrow, hand-selected sightlines.

\begin{figure*}[t]
\centering
\includegraphics[width=\textwidth]{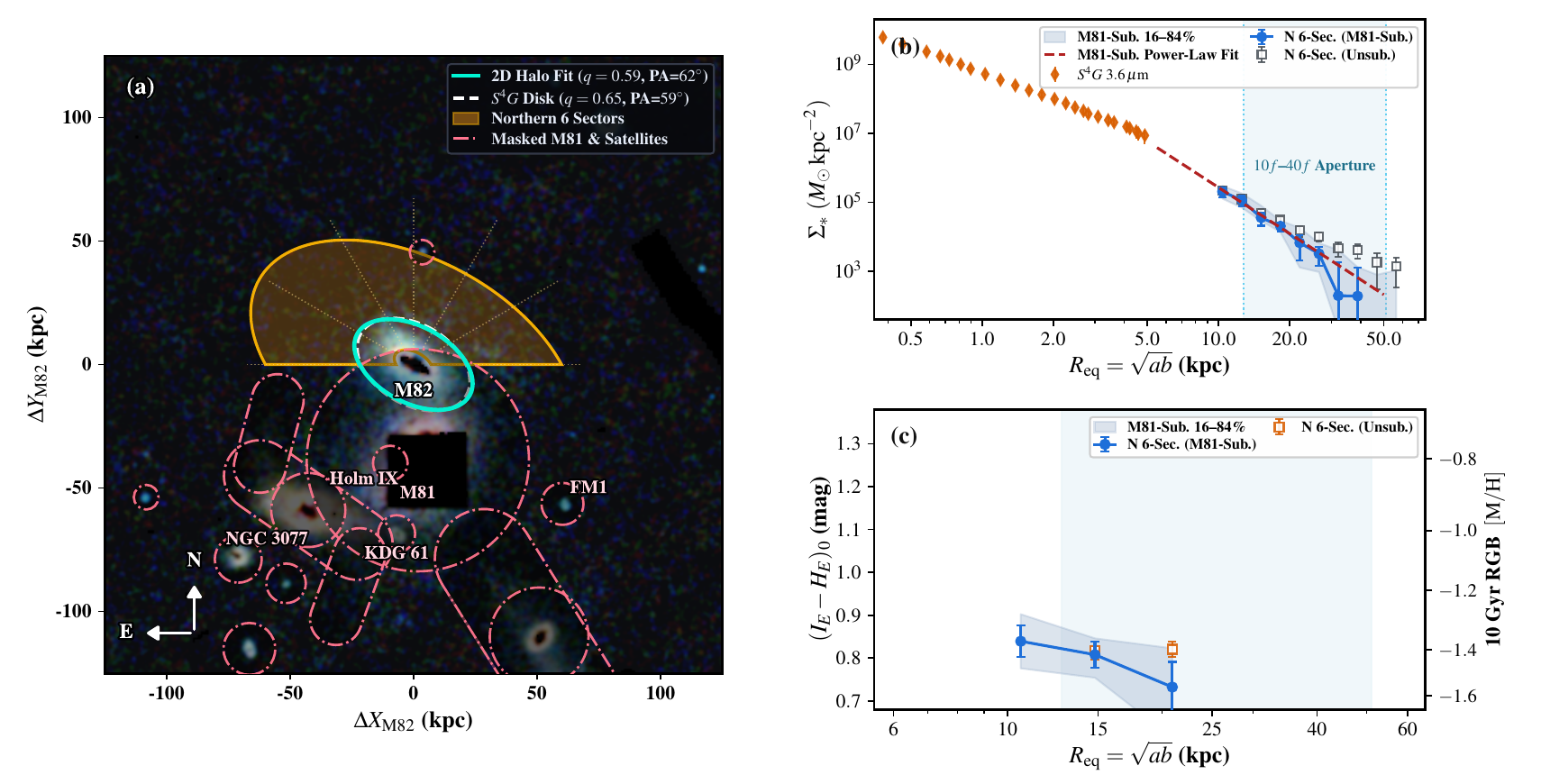}
\caption{The properties of M82's stellar halo.
\textbf{(a)}~\textit{Euclid} RGB density map centered on M82, comparing the 2D-fitted outer-halo ellipse ($q = 0.59$, $\mathrm{PA} = 62^\circ$; solid cyan) and the $S^4G$ disk ($q = 0.65$, $\mathrm{PA} = 59^\circ$; dashed white) at $R_{\rm eq} = 20\,\mathrm{kpc}$, alongside the northern 6-sector analysis region (amber) and masked M81 and satellites (dash-dotted pink).
\textbf{(b)}~Stellar mass surface density profile $\Sigma_*(R_{\rm eq})$ combining inner $S^4G\ 3.6\,\mu\mathrm{m}$ photometry (orange diamonds), the 2D M81-subtracted northern 6-sector median (blue circles; 16th--84th percentile scatter shaded), the unsubtracted profile (open gray squares), and the M81-subtracted power-law fit ($\alpha = -4.45 \pm 0.54$; dashed red). Shaded blue marks the mass-scaled halo aperture ($R_{\min} \in [10f, 40f]\,\mathrm{kpc}$). 
\textbf{(c)}~Median $(I_E - H_E)_0$ color (left axis) and $10\,\mathrm{Gyr}$ PARSEC $[\mathrm{M/H}]$ (right axis) for the 2D M81-subtracted northern 6-sector median (blue circles) versus the unsubtracted profile (open orange squares).}
\label{fig:m82_triptych}
\end{figure*}

Across the outer halo ($R_{\rm eq} \approx 20\text{--}100\,\mathrm{kpc}$), our \textit{Euclid} minor-axis wedges closely reproduce the independent Subaru/HSC minor-axis density and metallicity profiles of \citet{Smercina2020}, providing an end-to-end validation of our \textit{Euclid} star--galaxy separation, background subtraction, and stellar-populations calibration.  Comparing the full 12-sector median against the minor-axis wedges shows that the minor-axis region adopted by \citet{Smercina2020} already captured M81's halo behavior reasonably well: both yield consistent power-law slopes ($\alpha = -3.10 \pm 0.21$ versus $-2.91 \pm 0.25$) and shallow outer metallicity gradients declining gently toward $[\mathrm{M/H}] \approx -1.3$, with only a modest offset in normalization and integrated aperture mass ($M_{*,10\text{--}40}^{\mathrm{scaled}} = 3.92^{+0.52}_{-0.46} \times 10^8\,M_\odot$ versus $2.57^{+0.31}_{-0.27} \times 10^8\,M_\odot$). The small ($\lesssim 0.1\,\mathrm{dex}$) metallicity offset between our \textit{Euclid} $(I_E - H_E)_0$ scale and the converted \citet{Smercina2020} $\langle g - i \rangle$ profile lies well within the azimuthal sector-to-sector scatter and expected differences between optical and near-infrared isochrone calibrations.

\subsection{The Stellar Halo of M82}
\label{sec:m82_halo}

Figure~\ref{fig:m82_triptych} and Table~\ref{tab:halo_profiles} summarize the stellar halo of M82, which lies only $38.8\,\mathrm{kpc}$ in projection north of M81. Because M81's extended halo supplies more than half of the apparent RGB star counts across M82's outer field, isolating M82's intrinsic halo requires modeling and subtracting M81's 2D surface density and radial color distribution across M82's northern sectors, while anchoring the sky background in the $R_{\mathrm{M81}}>190$\,kpc sky. Across $R_{\rm eq} = 6.5\text{--}36\,\mathrm{kpc}$ in the northern half-plane, M82's 2D halo geometry closely follows its $S^4G$ disk ($q = 0.59 \pm 0.03$, $\mathrm{PA} = 62^\circ \pm 2^\circ$ versus $q_{\rm disk} = 0.65$, $\mathrm{PA} = 59^\circ$; Panel~a).

Subtracting M81's foreground halo substantially changes M82's inferred outer density profile and stellar populations (Panels~b and c). Without M81 subtraction, M81's shallower $R^{-3.10}$ wing flattens M82's apparent northern profile to $\alpha = -3.18 \pm 0.30$ and biases its outer RGB colors redward. Removing M81's contribution reveals a much steeper intrinsic falloff of $\alpha = -4.45 \pm 0.54$ and a reduced halo mass of $M_{*,10\text{--}40}^{\mathrm{scaled}} = 0.38^{+0.08}_{-0.06} \times 10^8\,M_\odot$ --- roughly half our unsubtracted estimate and substantially lower than the $2.1 \times 10^8\,M_\odot$ outside $10\,\mathrm{kpc}$ reported by \citet{Smercina2020} without full 2D M81 subtraction. At the same time, M81 subtraction shifts M82's outer RGB colors blueward, tracing a negative metallicity gradient from $[\mathrm{M/H}] = -1.37 \pm 0.05$ at $R_{\rm eq} = 10.6\,\mathrm{kpc}$ to $[\mathrm{M/H}] = -1.55 \pm 0.13$ at $20.9\,\mathrm{kpc}$, in good agreement with the minor-axis measurement of $[\mathrm{M/H}] = -1.62 \pm 0.20$ across $15\text{--}45\,\mathrm{kpc}$ by \citet{Velguth2024}. Together, this steep outer truncation and metal-poor envelope indicate that M82's stellar halo is relatively compact, perhaps reflecting its interaction with M81.

\begin{figure*}[t]
\centering
\includegraphics[width=\textwidth]{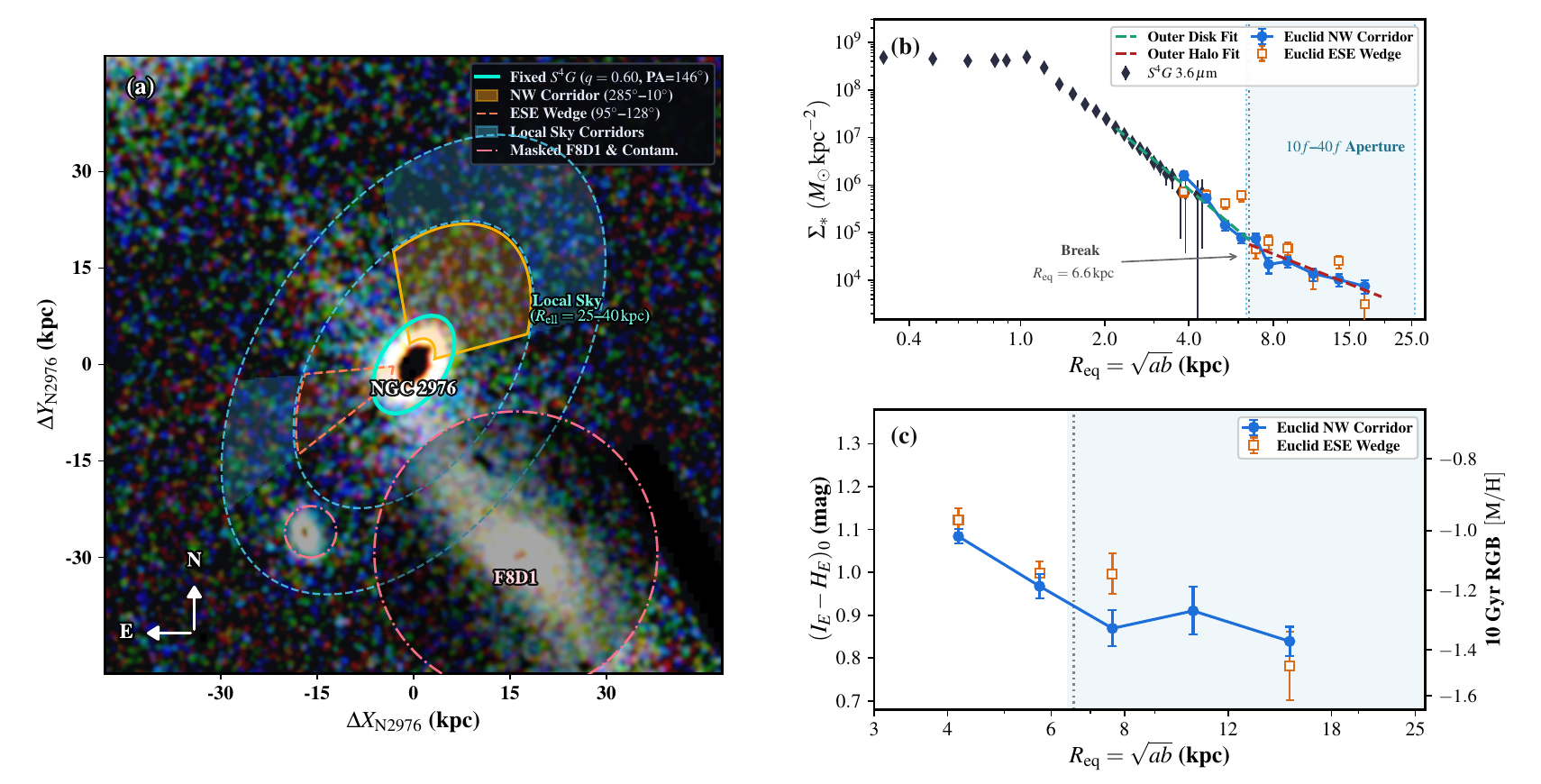}
\caption{The outer disk and stellar halo of NGC~2976.
\textbf{(a)}~\textit{Euclid} RGB density map centered on NGC~2976, showing the fixed $S^4G$ ellipse ($q = 0.60$, $\mathrm{PA} = 146^\circ$; solid cyan) at the break radius ($R_{\rm eq} = 6.6\,\mathrm{kpc}$), alongside the NW clean wedge (amber), ESE check wedge (dashed orange), local sky corridors (blue shading), and masked F8D1 and compact contaminant (dash-dotted pink).
\textbf{(b)}~Stellar mass surface density profile $\Sigma_*(R_{\rm eq})$ combining inner $S^4G\ 3.6\,\mu\mathrm{m}$ photometry (dark diamonds) with the M81-subtracted \textit{Euclid} NW profile (blue circles), ESE check wedge (open orange squares), and broken power-law fits to the outer disk ($\alpha_{\rm disk} = -4.93 \pm 0.24$; dashed green) and outer halo ($\alpha_{\rm halo} = -2.33 \pm 0.39$; dashed red). Shaded blue marks the mass-scaled halo aperture ($R_{\min} \in [10f, 40f]\,\mathrm{kpc}$).
\textbf{(c)}~Median $(I_E - H_E)_0$ color (left axis) and $10\,\mathrm{Gyr}$ PARSEC $[\mathrm{M/H}]$ (right axis) for the \textit{Euclid} NW profile (blue circles) and ESE check wedge (open orange squares).}
\label{fig:ngc2976_triptych}
\end{figure*}

\subsection{The Outer Disk and Stellar Halo of NGC~2976}
\label{sec:ngc2976}

Figure~\ref{fig:ngc2976_triptych} and Table~\ref{tab:halo_profiles} summarize our structural and stellar-population measurements for NGC~2976, a low-mass dwarf spiral ($M_* = 1.8 \times 10^9\,M_\odot$) on the southwestern outskirts of the M81 group ($\approx 87\,\mathrm{kpc}$ in projection from M81). Because F8D1's tidal debris to the southeast and foreground cirrus prevent an unconstrained 2D shape fit, we fix NGC~2976's outer geometry to its $S^4G$ disk isophotes ($q = 0.60$, $\mathrm{PA} = 146^\circ$) and measure its radial profile along a northwestern (NW) corridor directed away from the F8D1 stream, cross-checked against a narrow east-southeastern (ESE) wedge and anchored by local sky corridors (Panel~a). Although we subtract our 2D M81 halo model for consistency with M82, M81's contribution at NGC~2976's distance ($R_{\rm eq,M81} > 100\,\mathrm{kpc}$) is negligible.

Joining the \textit{Euclid} NW profile smoothly onto the inner $S^4G\ 3.6\,\mu\mathrm{m}$ photometry reveals a clear two-component structure (Panels~b and c). Beyond the inner disk previously mapped with \textit{HST} \citep{Williams2010}, NGC~2976 declines steeply as $\alpha_{\rm disk} = -4.93 \pm 0.24$ before breaking at $R_{\rm eq} = 6.6\,\mathrm{kpc}$ into a shallower, metal-poor outer component, which we attribute to a stellar halo ($\alpha_{\rm halo} = -2.33 \pm 0.39$). Across this break, the median RGB color shifts blueward, corresponding under our fiducial $10\,\mathrm{Gyr}$ calibration to a drop from $[\mathrm{M/H}] = -1.02 \pm 0.02$ at $R_{\rm eq} = 4.2\,\mathrm{kpc}$ to a metal-poor plateau of $[\mathrm{M/H}] \approx -1.33$ to $-1.37$ across $R_{\rm eq} = 7.6\text{--}15.3\,\mathrm{kpc}$ (a shift likely reinforced by a transition from an intermediate-age outer disk to an older stellar halo). The ESE wedge exhibits a closely matched outer surface density and metal-poor color profile, supporting the interpretation that this symmetric envelope is genuinely associated with NGC~2976 rather than arising solely from asymmetric tidal debris. Integrating the outer power law across the mass-scaled aperture yields $M_{*,10\text{--}40}^{\mathrm{scaled}} = 0.17^{+0.03}_{-0.02} \times 10^8\,M_\odot$ ($\approx 0.9\%$ of NGC~2976's stellar mass). Because the $>100\,\mathrm{kpc}$ tidal stream from the disrupting ultra-diffuse galaxy F8D1 passes near NGC~2976 in projection (\citealt{Zemaitis2023}; Figure~\ref{fig:map}), diffuse F8D1 debris could still contribute some light at large radii and render this mass an upper limit; nonetheless, the structural break and color transition provide a rare resolved-star constraint on the outer stellar envelope of a dwarf spiral galaxy.

\section{Discussion}
\label{sec:discussion}

In this paper, we have explored the promise of wide-field space-based imaging for studying resolved stellar populations in the Local Volume. By tying \textit{Euclid} catalogs to deeper archival \textit{HST} photometry in the M81 group, we evaluated competing star--galaxy selection criteria and charted their completeness and purity limits. Applying these selections to the \textit{Euclid} MER catalog yielded the largest contiguous resolved-star mosaic of the M81 group to date, mapping its tidal streams in unprecedented detail and enabling uniform measurements of the stellar halos of M81, M82, and NGC~2976. Here, we place these halo measurements in the context of the broader galaxy population, explore how the group environment has shaped M82 and the M81 group's diffuse stellar light, and reflect on lessons for future wide-field resolved-star efforts with \textit{Euclid} and \textit{Roman}.

\subsection{M81, M82 and NGC~2976 on the Stellar Halo Mass--Metallicity Relation}
\label{sec:disc_mh_relation}

\begin{figure*}[t]
    \centering
    \includegraphics[width=0.98\textwidth]{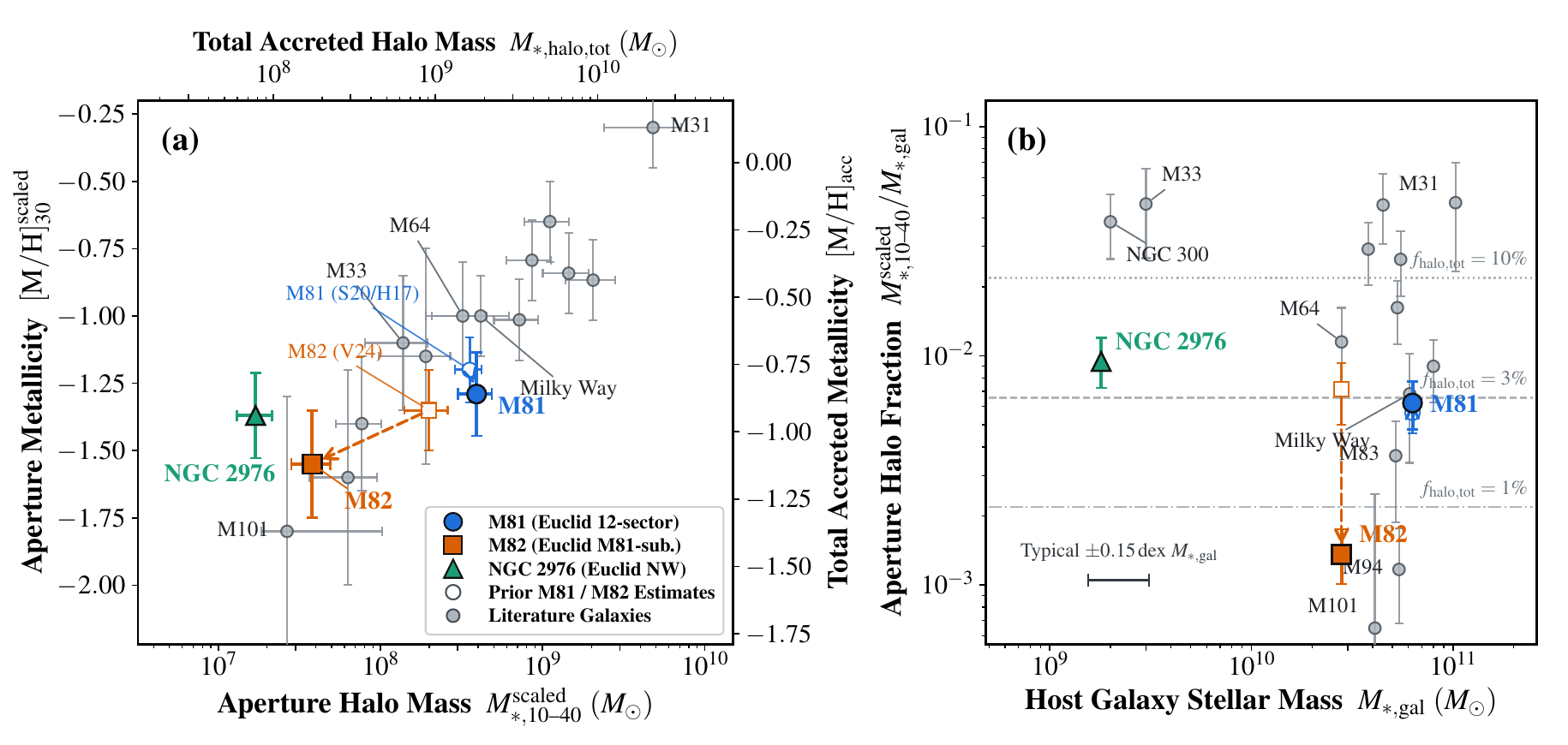}
    \caption{The Stellar Halo Mass--Metallicity Relation and Halo-to-Galaxy Stellar Mass Ratio across the M81 Group and Literature Sample. 
    \textit{Panel (a):} Outer-halo metallicity $[\mathrm{M/H}]_{30}^{\mathrm{scaled}}$ versus virial-scaled aperture stellar halo mass $M_{*,10\text{--}40}^{\mathrm{scaled}}$ (bottom and left axes), alongside the corresponding total accreted stellar halo mass $M_{*,\mathrm{halo,tot}} = 4.6\,M_{*,10\text{--}40}^{\mathrm{scaled}}$ and mass-weighted accreted metallicity $[\mathrm{M/H}]_{\mathrm{acc}} = [\mathrm{M/H}]_{30}^{\mathrm{scaled}} + 0.25\,\mathrm{dex}$ calibrated in Appendix~\ref{app:haloscale} (top and right axes). Filled colored symbols show our panoramic \textit{Euclid} measurements for M81 (blue circle; 12-sector median), M82 (orange square; M81-subtracted), and NGC~2976 (green triangle; NW outer halo), with total error bars combining empirical profile/color uncertainties with $20\%$ RGB-to-mass uncertainty and $0.15\,\mathrm{dex}$ color--metallicity systematic uncertainty (accounting for isochrone zero-point and age uncertainties; Appendix~\ref{app:iso_consistency}) in quadrature. Open markers and dashed arrows link prior minor-axis or pencil-beam estimates for M81 \citep{Harmsen2017, Smercina2020} and M82 \citep{Velguth2024} to our wide-field \textit{Euclid} values. Gray circles show resolved-star literature measurements converted onto our virial-scaled aperture convention (with $[\mathrm{M/H}] = [\mathrm{Fe/H}] + 0.43\,\mathrm{dex}$ where only $[\mathrm{Fe/H}]$ is reported and a $30\%$ aperture-extrapolation uncertainty added in quadrature; compilation from \citealt{Bell2026} with the addition of M64 \citep{Smercina2023_M64}, NGC~300 \citep{Jang2020_N300, Fielder2025}, and M33 \citep{Gilbert2022, Smercina2023}).
    \textit{Panel (b):} Aperture halo-to-galaxy stellar mass ratio $M_{*,10\text{--}40}^{\mathrm{scaled}}/M_{*,\mathrm{gal}}$ versus host galaxy stellar mass $M_{*,\mathrm{gal}}$, with dashed/dotted lines indicating constant total accreted halo mass fractions $f_{\mathrm{halo,tot}} = 4.6\,M_{*,10\text{--}40}^{\mathrm{scaled}}/M_{*,\mathrm{gal}}$ of $1\%$, $3\%$, and $10\%$, and a representative $\pm 0.15\,\mathrm{dex}$ uncertainty bar on $M_{*,\mathrm{gal}}$ shown in the lower left.}
    \label{fig:shmzr}
\end{figure*}

Nearby disk galaxies follow a tight correlation between accreted stellar halo mass and outer-halo metallicity \citep{Harmsen2017, Bell2017, Smercina2020}, reflecting the mass--metallicity relation of the disrupted dwarf satellites that built their halos \citep{Deason2016, DSouza2018_MNRAS}. Figure~\ref{fig:shmzr} places our \textit{Euclid} measurements of M81, M82, and NGC~2976 onto this relation alongside nearby galaxies with resolved-star halo mass and metallicity detections \citep{Ibata2014, Harmsen2017, Jang2020, Jang2020_N300, Gilbert2022, Gozman2023, Smercina2023, Smercina2023_M64, Fielder2025, Bell2026}, all placed on our uniform $M_*^{1/4}$-scaled aperture convention ($M_{*,10\text{--}40}^{\mathrm{scaled}}$ and $[\mathrm{M/H}]_{30}^{\mathrm{scaled}}$; Appendix~\ref{app:haloscale}) and including $20\%$ RGB-to-mass and $0.15\,\mathrm{dex}$ color--metallicity systematic uncertainties (Appendix~\ref{app:iso_consistency}) on our \textit{Euclid} points.

Overall, all three M81-group members fit naturally within expectations for resolved stellar halos across more than a factor of 30 in host galaxy stellar mass. M81's azimuthal-median halo sits squarely on the relatively low-mass, metal-poor side of the Milky Way--mass galaxy population, confirming its quiet prior accretion history \citep{Bell2017,Monachesi_2019,Smercina2020}. For M82, subtracting M81's overlapping halo reduces the inferred halo mass by a factor of several relative to prior minor-axis estimates without strongly altering its inferred metallicity \citep{Smercina2020,Velguth2024}, bringing M82 closer to the halo mass--metallicity relation (Panel~a). Finally, our first resolved-star detection of an outer stellar halo in the dwarf spiral NGC~2976 places it near the low-mass extrapolation of the mass--metallicity relation and alongside NGC~300 and M33 in total halo mass fraction ($\sim 1\text{--}4\%$; Panel~b). While these observed halo fractions are higher than early predictions from subhalo-abundance and halo-occupation modeling ($\sim 0.1\text{--}1\%$ at this mass scale; \citealt{Purcell2007}), they align better with modern high-resolution cosmological zoom-in simulations of $M_* \sim 10^9\,M_\odot$ galaxies \citep{Tau2025, Tau2026}. Even allowing for possible low-level contamination from the overlapping F8D1 stream, NGC~2976 adds a valuable empirical data point in a mass regime where resolved-star halo measurements remain exceedingly rare.

\subsection{Tidal Stripping and the Assembly of the M81 Group's Diffuse Halo}
\label{sec:disc_group_igl}

Taken together, our panoramic decomposition of M81, M82, NGC~2976, and the surrounding tidal debris clarifies how ongoing interactions are assembling the M81 group's diffuse halo. 

Building on previous work \citep{Smercina2020,Velguth2024}, the results from our 2D deblending further support the idea that M82 retains a distinct, metal-poor stellar halo ($[\mathrm{M/H}]_{30}^{\mathrm{scaled}} = -1.55 \pm 0.13$) despite its distorted disk, intense central starburst, and close projected separation ($38.8\,\mathrm{kpc}$) from M81. Its unusually steep outer slope ($\alpha = -4.45 \pm 0.54$) is among the steepest measured around any nearby disk or starburst galaxy \citep[cf.\ 2D power law density slopes $\alpha \approx -2.5$ to $-4.0$ in GHOSTS and Subaru/HSC galaxies;][]{Harmsen2017, Smercina2020,Gozman2023,Bell2026}, and is steeper than those recovered for simulations of isolated MW-mass galaxies \citep[e.g.,][]{Monachesi_2019,Font2020}. Such simulations find that breaks to steeper power laws in the outer parts of halo profiles are not uncommon, and usually reflect the signature of a pile up of satellite debris at its apocenter \citep{Deason2013,Monachesi_2019}. It is notable in this context though that M82's halo profile is steep across its whole measured (modest) extent from $R_{\mathrm{eq}}\sim10\text{--}30$\,kpc, before it becomes difficult to detect. 

A steep profile may also reflect the influence of tidal stripping of M82's halo during its previous pericentric passage with M81 (thought to be at least 200\,Myr ago; \citealt{Yun1999}, but SFH evidence from M81 and M82 instead suggest a pericenter $\sim$1\,Gyr ago; \citealt{Rao2026_M81}). M82's halo drops below $10^4\,M_\odot\,\mathrm{kpc}^{-2}$ at $\sim30$\,kpc radius, perhaps signaling the radius at which its halo is stripped. Interestingly, this is outside rough estimates of M82's tidal radius of $\sim10$\,kpc \citep{Smercina2020}, assuming that it is as close to M81 as its projected separation allows. It is possible that this may signal that M82 has a line of sight distance difference that brings its tidal radius towards $\sim30$\,kpc, or that halo material takes time to unbind from its host. At any rate, the survival of M82's inner stellar halo places an informative joint constraint on dynamical models of the encounter: the interaction had to be strong enough to destabilize M82's disk and trigger massive gas inflow without completely unbinding its stellar halo. It may be of interest to simulators to explore the insights that stellar halos of large satellite galaxies can give into the mechanisms and progress of the tidal stripping and eventual merger of galaxies. Such calculations may also be helpful in interpreting the stellar halo constraints on NGC 2976; there is a faint \ion{H}{1} streamer connecting NGC 2976 to the central parts of the M81 group \citep{Chynoweth2008,deBlok2018}, suggesting that it could have also experienced important tidal effects. 

Distinguishing coherent stellar halos from tidal debris across a wide field also reshapes how we account for the M81 group's diffuse stellar mass budget. In narrower surveys of the group core, M82's outer envelope and the surrounding debris were folded into the broader accounting of M81's accreted halo \citep[e.g.,][]{Smercina2020}. Our ability to account for the contribution of M81's halo to M82 halo measurements instead suggest a more compact, less massive stellar halo for M82. To the extent that the halo remains associated with M82, it should not be counted toward M81's aggregate halo. Rather, the primary ongoing contributors to M81's growing outer halo and intragroup light (IGL) are the group's actively disrupting satellites: NGC~3077's unbound material ($\sim 3.4\times10^8M_{\odot}$ with ${\mathrm{[M/H]\sim}-0.7}$; \citealt{Smercina2020}) and F8D1's $>100$\,kpc-long tidal stream ($\sim 3\times10^7M_{\odot}$ with ${\mathrm{[M/H]\sim}-1.15}$, deposited directly into M81's outer halo; \citealt{Zemaitis2023}), which together contribute nearly $4\times10^8M_{\odot}$ of material to M81's halo --- matching the current mass within M81's scaled $10\text{--}40\,\mathrm{kpc}$ halo aperture. This contribution is clearly going to grow as the tidal disruption of its group members continues.

It is also interesting to reflect on the striking differences between the view of the M81 group's tidal interactions in cool and cold gas on one hand, and stars on the other. Almost half of the M81 group's \ion{H}{1} and H$_2$ gas lies in its tidal envelope \citep{Walter2002,Chynoweth2008,Wilson2012,deBlok2018}. As spectacular as the stellar halo and streams maps in \citet{Okamoto2015}, \citet{Smercina2020} or Figure~\ref{fig:map} are, summing up M81's and M82's scaled halo masses ($M_{*,10\text{--}40}^{\mathrm{scaled}}$) and the stripped debris from NGC 3077 and F8D1, this material comprises only $\sim1$\% of the group's total stellar mass. Consistent with cosmological simulations of merging and group assembly, extended \ion{H}{1} disks strip far earlier than compact stellar bodies, which only build massive halos once dynamical friction drives satellite coalescence \citep[e.g.,][]{Barnes2002,Hopkins2013}. Unlike evolved merger remnants such as M31 \citep{DSouza2018_M31,Hammer_2018} or Centaurus~A \citep{Crnojevic2016,Wang2020}, the M81 group is caught before its major galaxies have merged, showing that severe gaseous stripping and starburst consumption can precede the main phase of stellar halo growth by gigayears, an important distinction when interpreting the histories of merger remnants.

\subsection{The promise and limitations of space-based wide-area imaging with \textit{Euclid} and \textit{Roman}}
\label{sec:disc_euclid}

One of the pleasant features (or surprises, depending on your expectations --- we were surprised!) of this study is the outstanding quality of \textit{Euclid} DR1-Foundation MER catalog outputs for sparse-field resolved star science. Although deep ground-based stellar halo studies \citep[e.g.,][]{Crnojevic2016,Smercina2020,Gozman2023,Fielder2025,Bell2026} reach comparable (or deeper) point-source detection limits than \textit{Euclid}'s Wide survey, \textit{Euclid}'s compact and stable VIS PSF gives star--galaxy separation better than that possible with these deep ground-based surveys \citep[e.g.,][]{Smercina2020,Bell2026}. \textit{Euclid} effective limiting surface brightnesses (transforming RGB counts into $V$-band surface brightness) spans $\mu_V \sim 30.4\text{--}32.4$\,mag\,arcsec$^{-2}$ on 1$\arcmin$--10$\arcmin$ scales, matching or exceeding ground-based performance, with much improved uniformity (Appendix \ref{app:sensitivity}). The impacts of this combination of depth and uniformity are clear for this current study --- revealing an extension of the F8D1 tidal stream, and allowing attempts at disentangling the M81 group members' stellar halos, a particularly impactful exercise for M82's stellar halo. MER catalog products fail in crowded regions (Figure~\ref{fig:CMD_comp}), and studies using \textit{Euclid} data in crowded fields will need to use \texttt{DOLPHOT} \citep{Dolphin00} or other crowded field photometry package (e.g., \texttt{crowdphot}, the framework in development for \textit{Roman} PSF photometry) for the required degree of completeness and photometric accuracy \citep{Weisz_Euclid,Shariat2026}. Even in uncrowded fields, dedicated PSF photometry appears to be impactful \citep{Weisz_Euclid}, although may be challenging to scale across the entire \textit{Euclid} footprint.    

A limitation of \textit{Euclid} and \textit{Roman} wide-field imaging is the limited stellar temperature sensitivity available at $\lambda\gtrsim600$\,nm. {\it Euclid}'s $I_E$ through $H_E$ filter suite lacks sensitivity to hotter stellar temperatures, limiting the accuracy available for studying hot stellar populations \citep[e.g.,][]{Dalcanton2012_NIR,Lindberg2025}. This limitation is illustrated by M82's stellar halo measurements. While M82's halo is dominated by metal-poor RGB stars, it also (remarkably) hosts a sub-dominant halo of red intermediate-age helium burning stars \citep[reflecting star formation in M82's circumgalactic medium;][]{Rao2026} that cannot be distinguished at \textit{Euclid}'s color accuracy from metal-poor RGB stars. These stars do not materially affect the stellar halo mass inferences, as they are few in number, but \textit{Euclid} alone is unable to map these important and unique stellar populations.  It is possible that the addition of ground-based blue magnitude information (from e.g., Subaru or the Rubin Observatory; \citealt{HSC}, \cite{LSST}), blue space-based imaging from the \textit{CSST} \citep{CSST}, or targeted campaigns from \textit{HST} would be helpful to improve stellar temperature measurements.

\section{Conclusions}
\label{sec:conclusions}

Using \textit{Euclid} DR1-Foundation MER catalog photometry, we have constructed the largest contiguous resolved-star map of the M81 group ($D = 3.61\,\mathrm{Mpc}$) to date, charting its stellar halos and tidal debris out to the group's virial radius ($R_{\mathrm{M81}}<400\,\mathrm{kpc}$). Our main conclusions are as follows. 
\begin{enumerate}
    \item Simple VIS concentration cuts on standard \textit{Euclid} MER catalogs ($\Delta\mu < -2.60$) recover faint RGB stars across uncrowded halo fields ($\Sigma_{\mathrm{Euclid}} \le 250\,\mathrm{arcmin}^{-2}$) with high completeness ($81\%\text{--}88\%$), reaching $87\%\text{--}96\%$ purity within the \textit{HST}-calibrated halo regime ($55 \le \Sigma_{\mathrm{Euclid}} \le 250\,\mathrm{arcmin}^{-2}$). Although sample purity naturally declines in sparser outer fields as halo density fades toward the background floor, \textit{Euclid}'s space-based PSF yields a near-uniform distribution of foreground stars and unresolved galaxies, leaving sensitivity governed by Poisson shot noise on small scales and background-galaxy angular clustering on large scales, and reaching $\mu_{V,3\sigma} \approx 30.4\text{--}32.4\,\mathrm{mag\,arcsec}^{-2}$ across $1'\text{--}10'$ scales.
    \item Mapping the entire group in a single uniform view, with stellar population leverage from $(I_E - H_E)_0$ colors, reveals the full sweep of its tidal interactions. Our coverage uncovers the previously unmapped southwestern continuation and apparent apocenter pile-up of F8D1's $>100\,\mathrm{kpc}$ tidal stream, revealing a core-to-tail color difference. The map separates the metal-poor S-shaped outer tails of NGC~3077 from its more metal-rich inner debris, and finds no additional coherent tidal streams brighter than $\mu_V \approx 31\,\mathrm{mag\,arcsec}^{-2}$ on several-arcminute scales across the uncrowded $R_{\mathrm{M81}} < 400\,\mathrm{kpc}$ footprint.
    \item Panoramic coverage shows that M81 possesses a relatively round outer halo ($q = 0.82 \pm 0.04$) while confirming prior minor-axis estimates of its mass, slope, and metallicity. Subtracting M81's overlapping halo around M82 reveals a surprisingly steep, compact halo ($\alpha = -4.45 \pm 0.54$), and our wide-field profile yields the first resolved-star detection of an outer stellar halo in the dwarf spiral NGC~2976, extending halo measurements into the poorly constrained $M_* \sim 10^9\,M_\odot$ regime. Across more than a factor of 30 in host stellar mass, all three stellar halos fall naturally along the stellar halo mass--metallicity relation.
    \item Separating coherent stellar halos from stripped debris demonstrates that ongoing halo growth in the M81 group is driven by the disrupting satellites NGC~3077 and F8D1, whereas M82 retains its inner halo despite its starburst and disk distortion. In stark contrast to the group's sprawling \ion{H}{1} bridges, which contain nearly half of its cool and cold gas, only $\sim 1\%$ of the group's stars reside in extended halos and tidal debris, catching the buildup of the M81 group halo and intragroup light at an early stage.
    \item The combination of wide-field coverage, PSF stability, and low background-galaxy contamination makes space-based surveys with \textit{Euclid} and \textit{Roman} transformative for mapping diffuse stellar structure across nearby galaxy groups using resolved stellar populations. Coupling crowded-field PSF photometry in inner galaxies with deep blue optical and UV follow-up from the ground and space will overcome crowding and red/near-infrared temperature degeneracies, unlocking age- and metallicity-resolved halo archaeology across the Local Volume.
\end{enumerate}
\vspace{-0.3cm}

\begin{acknowledgments}

This work has made use of the Euclid DR1 data from the \textit{Euclid} mission of the European Space Agency (ESA), 2026, \url{https://doi.org/10.57780/esa-d079c51}.
This work was supported in part by NASA under grant number 80NSSC24K0084 under solicitation NNH22ZDA001N-ROMAN: Nancy Grace Roman Space Telescope Research and Support Participation Opportunities. AM acknowledges support from the ANID FONDECYT Regular 1251882, from the ANID BASAL project FB210003, and funding from the HORIZON-MSCA-2021-SE-01 Research and Innovation Programme under the Marie Sklodowska-Curie grant agreement number 101086388.
KG acknowledges support from the KASI-KIPAC Rubin Observing Specialist Fellowship. 
BNV is supported by the National Science Foundation Graduate Research Fellowship, grant No. DGE-2236868.

EFB conceived of the idea and led the coding, plotting, and writing. AS, EFB, KG, and AM were pivotal in assembling the \textit{HST} data used to characterize the \textit{Euclid} observations. All other authors contributed to the paper framing, plot design, and writing. EFB used generative artificial intelligence tools (Claude Code Sonnet 5.5 and Google Gemini 4 Hydrogen) to restructure legacy code \citep[e.g.,][]{Bell2026}, assist with data ingestion and analysis scripts, and format figures, and used Google Gemini to assist with literature searches, drafting, and editing text. All code, analyses, and text were thoroughly reviewed and verified by the authors, who take full responsibility for the scientific results and content of this paper.

\end{acknowledgments}

\paragraph{Software}
 \texttt{Matplotlib} \citep{matplotlib}, \texttt{NumPy} \citep{numpy-guide,numpy}, \texttt{Astropy} \citep{Astropy13,astropy}, \texttt{SciPy} \citep{scipy}, \texttt{dustmaps} \citep{dustmaps}, \texttt{emcee} \citep{Foreman-Mackey_2013}, \texttt{pandas} \citep{Pandas}

\appendix
\section{A. Empirical Surface Brightness Sensitivity in Euclid Resolved Star Counts}
\label{app:sensitivity}

\begin{figure}
\centering
\includegraphics[width=0.6\columnwidth]{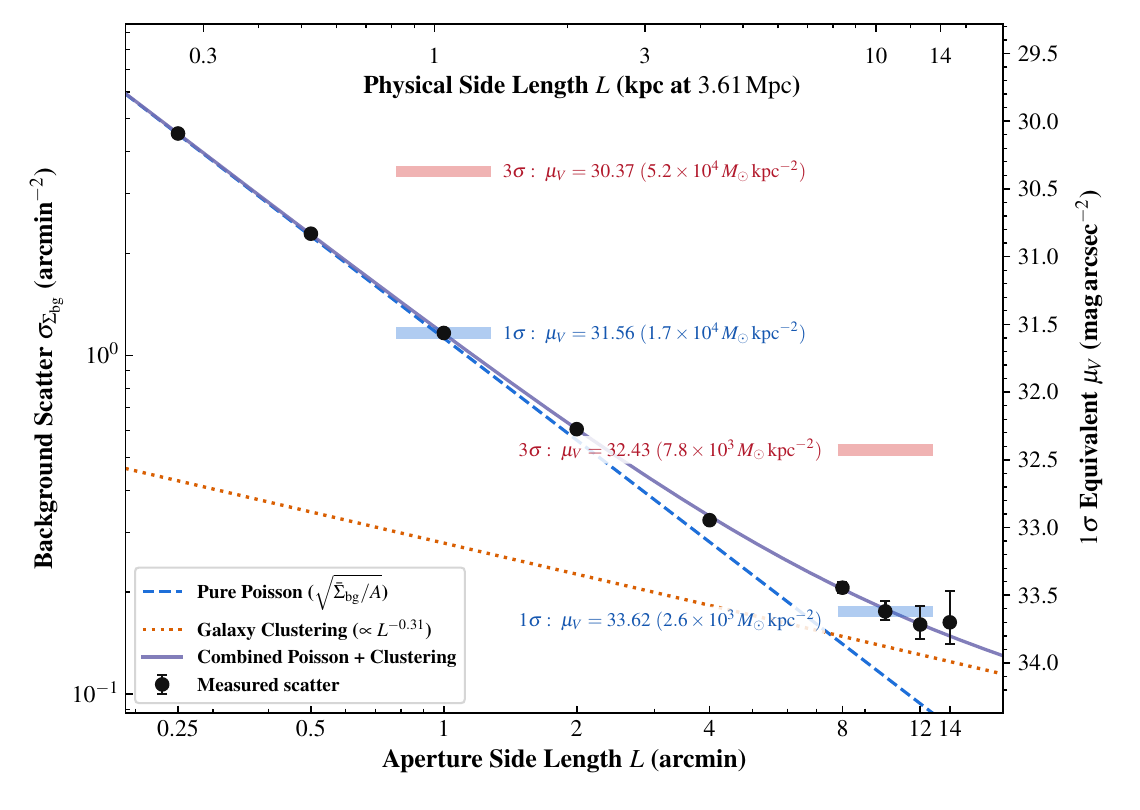}
\caption{Empirical background scatter $\sigma_{\Sigma_{\rm bg}}$ (left axis) and equivalent $1\sigma$ $V$-band surface brightness $\mu_{V,1\sigma}$ (right axis; tied to our $10\,\mathrm{Gyr}$ M81 halo calibration at $D = 3.61\,\mathrm{Mpc}$) as a function of square aperture side length $L$ (bottom axis in arcmin; top axis in $\mathrm{kpc}$). Black circles show the standard deviation across non-overlapping cells in the outer field ($R_{\rm M81} \ge 200\,\mathrm{kpc}$). Curves show Poisson shot noise ($\sqrt{\bar{\Sigma}_{\rm bg}/L^2}$; dashed blue), the power-law background-galaxy clustering floor ($\propto L^{-0.31}$; dotted orange), and their quadrature sum (Equation~\ref{eq:bg_scaling}; solid purple). Shaded blue ($1\sigma$) and red ($3\sigma$) bars highlight our sensitivity on dwarf/stream scales ($L = 1'$) and outer-halo scales ($L = 10'$).}
\label{fig:app_sb}
\end{figure}

To quantify the surface brightness sensitivity of our extinction-corrected \textit{Euclid} RGB selection ($24.45 \le I_{E,0} < 25.65$, $0.20 \le (I_E - H_E)_0 < 2.00$, $\Delta\mu < -2.60$), we measure the field-to-field scatter $\sigma_{\Sigma_{\rm bg}}(L)$ at $R_{\rm M81} \ge 200\,\mathrm{kpc}$. After masking known group members and enforcing a $2'$ buffer around survey edges and chip gaps, we tile the unmasked footprint with non-overlapping $L \times L$ apertures ($0.25' \le L \le 14'$).

As shown in Figure~\ref{fig:app_sb}, the empirical scatter is well fit across all scales by the quadrature sum of Poisson shot noise and a power-law clustering floor:
\begin{equation}
\sigma_{\Sigma_{\rm bg}}(L, \bar{\Sigma}_{\rm bg}) = \sqrt{\frac{\bar{\Sigma}_{\rm bg}}{L^2} + \left(\epsilon_1\,\bar{\Sigma}_{\rm bg}\,L^{-\beta}\right)^2},
\label{eq:bg_scaling}
\end{equation}
where $\bar{\Sigma}_{\rm bg} = 1.26\,\mathrm{arcmin}^{-2}$ is the mean outer-field background density within the $2'$-buffered $R_{\rm M81} \ge 200\,\mathrm{kpc}$ mask, $\epsilon_1 = 0.22$ ($0.221$) is the fractional clustering amplitude at $1'$, and $\beta = 0.31$ ($0.305$). This $L^{-0.31}$ scaling reflects the angular clustering of unresolved background galaxies \citep{Peebles1980}. Converting $\sigma_{\Sigma_{\rm bg}}$ to stellar mass density via our $10\,\mathrm{Gyr}$ M81 halo calibration ($\Upsilon_{\rm RGB} = 0.0148\,(M_\odot\,\mathrm{pc}^{-2})/\mathrm{arcmin}^{-2}$, $(M/L)_V = 2.0$) yields $3\sigma$ detection limits ranging from $\mu_{V,3\sigma} = 29.64\,\mathrm{mag\,arcsec}^{-2}$ at $L = 0.5'$ to $\mu_{V,3\sigma} = 30.37\,\mathrm{mag\,arcsec}^{-2}$ at $L = 1'$ and $\mu_{V,3\sigma} = 32.43\,\mathrm{mag\,arcsec}^{-2}$ at $L = 10'$. Assuming that $\epsilon_1$ is reasonably similar for comparable depth limits (an important assumption that should be checked), Equation~\ref{eq:bg_scaling} also provides a crude noise estimator for other \textit{Euclid} or \textit{Roman} CMD selections once $\bar{\Sigma}_{\rm bg}$ is measured.

\section{B. Consistency of Optical and Optical--NIR PARSEC Isochrones for low-intermediate metallicity RGB stars}
\label{app:iso_consistency}

\begin{figure}[t]
    \centering
    \includegraphics[width=0.6\linewidth,interpolate=true]{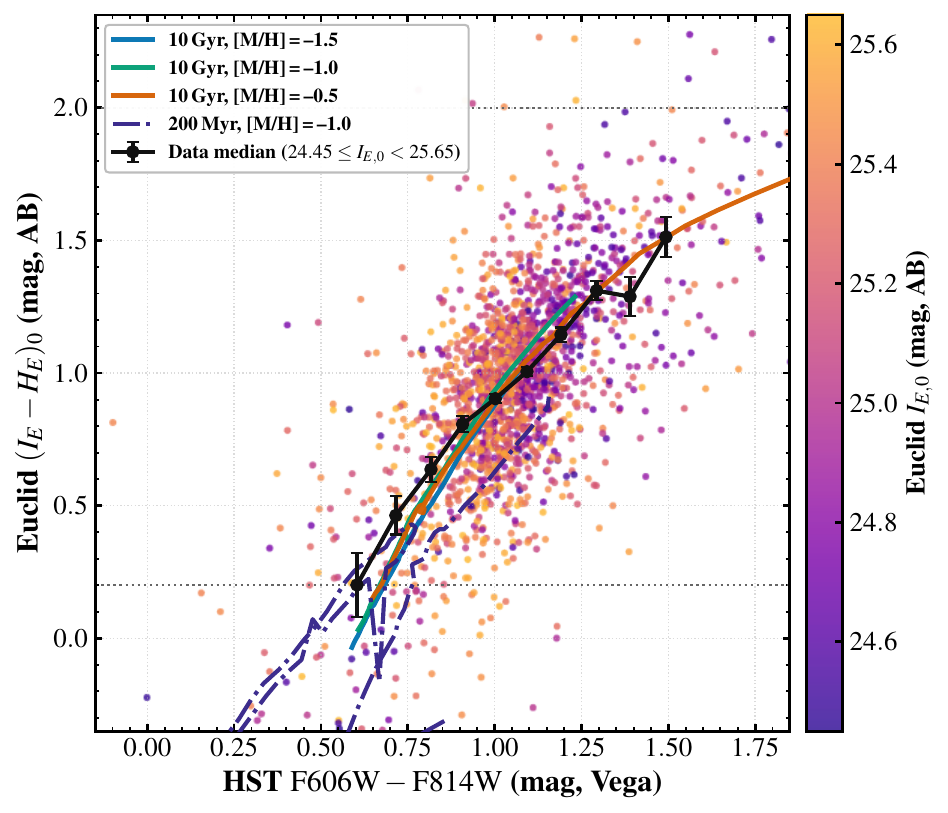}
    \caption{Foreground-extinction-corrected \textit{Euclid} $(I_E - H_E)_0$ (AB) versus extinction corrected \textit{HST} $\mathrm{F606W} - \mathrm{F814W}$ (Vega) color--color diagram for matched, uncrowded M81 halo point sources ($\Delta\mu < -2.60$, $\Sigma_{\mathrm{Euclid}} \le 250\,\mathrm{arcmin}^{-2}$) within our RGB selection window ($24.45 \le I_{E,0} < 25.65$\,AB), color-coded by $I_{E,0}$. Filled black circles with error bars denote the median $(I_E - H_E)_0$ and uncertainty on the median in $0.10$\,mag bins of $\mathrm{F606W} - \mathrm{F814W}$. Overlaid curves show the same unreddened PARSEC v1.2S isochrones \citep{Bressan2012} as in Figure~\protect\ref{fig:CMD_comp} ($10$\,Gyr RGB tracks at $[\mathrm{M/H}] = -1.5, -1.0,$ and $-0.5$, plus a $200$\,Myr track at $[\mathrm{M/H}] = -1.0$), while horizontal dotted lines mark the outer bounds of our RGB color selection ($0.20 \le (I_E - H_E)_0 < 2.00$).}
    \label{fig:app_color_color}
\end{figure}

When comparing metallicities inferred from \textit{Euclid} $(I_E - H_E)_0$ colors against literature \textit{HST} optical measurements, a potential systematic concern is whether bolometric correction inaccuracies between optical and near-infrared passbands introduce an artificial color zero-point offset between the model tracks. Notably, \citet{Weisz_Euclid} found a $\sim 0.1$\,mag offset between optical (\textit{HST}/ACS) and \textit{Euclid} (most notably, $I_E-Y_E$) PARSEC isochrones along the lower RGB of the globular cluster AM\,4. Obviously such an offset would be critical for resolved RGB star analysis for the M81 group. 

To test directly for any such discrepancy relevant for our study, Figure~\ref{fig:app_color_color} shows $(I_E - H_E)_0$ as a function of extinction-corrected \textit{HST} $\mathrm{F606W} - \mathrm{F814W}$ for matched point sources in uncrowded M81 halo fields restricted to our RGB magnitude window ($24.45 \le I_{E,0} < 25.65$\,AB). Restricting the sample to $I_{E,0} \ge 24.45$ excludes bright foreground Milky Way K and M dwarfs (which otherwise form a distinct sequence $\sim 0.2$--$0.4$\,mag bluer in $(I_E - H_E)_0$ at $\mathrm{F606W} - \mathrm{F814W} \gtrsim 0.9$ due to surface-gravity-dependent $\mathrm{H}^-$ and TiO/CaH opacity differences; \citealt{Bessell1988}). Across the full metallicity range spanned by the M81 halo RGB ($[\mathrm{M/H}] \approx -1.5$ to $-0.5$), the binned median $(I_E - H_E)_0$ of the observed stars tracks the $10$\,Gyr PARSEC v1.2S isochrones to within 0.1\,mag, with little sign of a systematic offset between the \textit{HST} optical and \textit{Euclid} optical--NIR color predictions. Although we do not use these colors in this paper, we note that we find no sign of systematic offsets between PARSEC expectations of \textit{HST} $\mathrm{F606W} - \mathrm{F814W}$ vs.\ $(I_E-Y_E)_0$, to within 0.05\,mag. We do not speculate why we do not see the magnitude of offsets seen by \citet{Weisz_Euclid}.

\section{C. Scaling stellar halo measurement apertures across galaxy masses}
\label{app:haloscale}

Because \textit{in-situ} disk stars dominate the inner regions of galaxies, resolved-star studies typically measure accreted stellar halos along the minor axis. Following \citet{Harmsen2017}, we define an elliptical minor-axis radius $R_{\mathrm{minor}}$ scaled by each halo's projected axis ratio $q_{\mathrm{halo}}$. Previous studies of Milky Way--mass galaxies typically measure halo mass within $10 < R_{\mathrm{minor}} < 40\,\mathrm{kpc}$ and metallicity near $R_{\mathrm{minor}} \approx 30\,\mathrm{kpc}$, applying an empirical aperture correction to recover the total halo mass \citep{Bell2017, Harmsen2017, Smercina2020}. To test whether fixed physical apertures remain unbiased in lower-mass galaxies, we analyze 140 edge-on central galaxies spanning $9.3 < \log_{10}(M_*/M_\odot) < 11.4$ in TNG50-1 \citep{Pillepich2019, Nelson2019}, identifying accreted star particles via \citet{Rodriguez-Gomez2016} and measuring $q_{\mathrm{halo}}$ from the 2D shape of each accreted halo between $10$ and $40\,\mathrm{kpc}$ (median $q_{\mathrm{halo}} = 0.65$, with a $16\mathrm{th}\text{--}84\mathrm{th}$ percentile range of $0.49\text{--}0.81$).

\begin{figure*}
    \centering
    \includegraphics[width=0.8\textwidth]{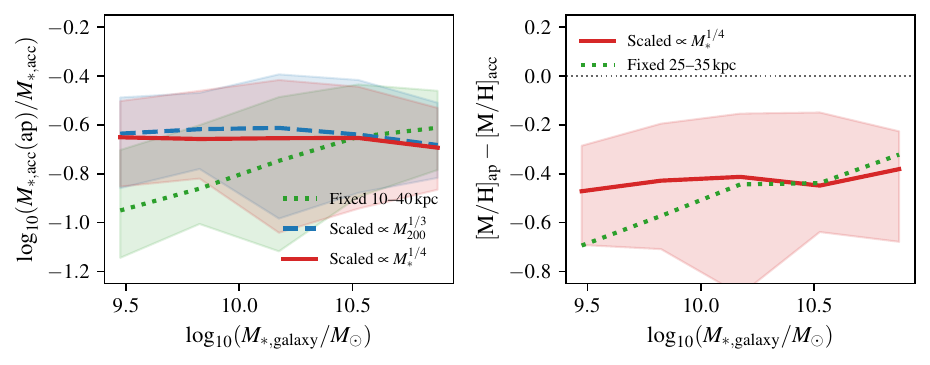}
    \caption{Exploration and calibration of offsets between aperture measurements of stellar halos, compared to measures for the full accreted stellar population for TNG50 galaxies. \textbf{Left:} Fraction of total accreted stellar mass recovered in a fixed $10 < R_{\mathrm{minor}} < 40\,\mathrm{kpc}$ annulus (green dotted) compared to annuli scaled by $(M_{200}/10^{12}\,M_\odot)^{1/3}$ (blue dashed) and $f = (M_*/3 \times 10^{10}\,M_\odot)^{1/4}$ (red solid), with $16\mathrm{th}\text{--}84\mathrm{th}$ percentile scatter bands. \textbf{Right:} Offset between mass-weighted median accreted metallicity $[\mathrm{M/H}]_{\mathrm{ap}}$ in a fixed $25 < R_{\mathrm{minor}} < 35\,\mathrm{kpc}$ annulus (green dotted) versus an $M_*^{1/4}$-scaled $25f < R_{\mathrm{minor}} < 35f\,\mathrm{kpc}$ annulus (red solid) and the global accreted median $[\mathrm{M/H}]_{\mathrm{acc}}$.}
    \label{fig:aperture_scaling}
\end{figure*}

As shown in Figure~\ref{fig:aperture_scaling} (green dotted curves), a fixed $10\text{--}40\,\mathrm{kpc}$ aperture under-samples the more compact halos of low-mass galaxies: from Milky Way--mass systems down to $\log_{10}(M_*/M_\odot) \approx 9.5$, the recovered accreted mass fraction drops by a factor of two, and the metallicity at $30\,\mathrm{kpc}$ drops by an additional $0.25\,\mathrm{dex}$ relative to the global accreted median. Scaling the aperture with virial radius ($R \propto M_{200}^{1/3}$) --- or equivalently with stellar mass via $M_* \propto M_{200}^{4/3}$ \citep{Behroozi2010}, using $f \equiv (M_*/3 \times 10^{10}\,M_\odot)^{1/4}$ normalized to $10f\text{--}40f\,\mathrm{kpc}$ ($25f\text{--}35f\,\mathrm{kpc}$ for metallicity) --- removes this mass bias. With $M_*^{1/4}$-scaled apertures, the median recovered accreted fraction remains constant at $\log_{10}(M_{*,\mathrm{acc}}(\mathrm{ap})/M_{*,\mathrm{acc}}) \approx -0.66$ ($\sim 0.4\,\mathrm{dex}$ scatter), and the metallicity offset stays flat at $\Delta[\mathrm{M/H}] \approx -0.43\,\mathrm{dex}$. We therefore adopt these $M_*^{1/4}$-scaled minor-axis apertures—denoted $M_{*,10\text{--}40}^{\mathrm{scaled}}$ and $[\mathrm{M/H}]_{30}^{\mathrm{scaled}}$ throughout the main text—leaving Milky Way--mass measurements unchanged while avoiding strong low-mass biases in galaxies such as NGC\,2976.

 \vspace{0.2cm}


\bibliography{M81_Euclid}
\bibliographystyle{aasjournal}




\end{document}